\documentclass{pas}

\setcitestyle{authoryear,round,semicolon}
\hypersetup{hypertexnames=false}
\newcommand{\pasacitet}[1]{\citet{#1}}
\newcommand{\pasacitep}[1]{\citep{#1}}

\usepackage[T1]{fontenc}
\usepackage[utf8]{inputenc}
\usepackage{lmodern}
\usepackage{graphicx}
\usepackage{booktabs}
\usepackage{lastpage}
\usepackage{microtype}
\usepackage{etoolbox}
\usepackage{array}
\usepackage{url}
\usepackage{multirow}
\usepackage{longtable}
\usepackage{needspace}
\usepackage{placeins}
\usepackage{ragged2e}
\usepackage{xcolor}
\usepackage{colortbl}
\usepackage{orcidlink}
\makeatletter
\@twoauthorstrue
\renewcommand{\auandname}{\space and\space}
\makeatother
\makeatletter
\expandafter\gdef\csname sourcecode@src1996AAS119499S\endcsname{1}
\expandafter\gdef\csname sourcecode@RC3\endcsname{2}
\expandafter\gdef\csname sourcecode@src2003AA401483H\endcsname{3}
\expandafter\gdef\csname sourcecode@KarachentsevChazov2025\endcsname{4}
\expandafter\gdef\csname sourcecode@Karachentsev2013\endcsname{5}
\expandafter\gdef\csname sourcecode@Anand2021\endcsname{16}
\expandafter\gdef\csname sourcecode@Huchra2012\endcsname{7}
\expandafter\gdef\csname sourcecode@src2011AJ142170H\endcsname{8}
\expandafter\gdef\csname sourcecode@src2000AAS141469H\endcsname{9}
\expandafter\gdef\csname sourcecode@src2010ApJ716792F\endcsname{10}
\expandafter\gdef\csname sourcecode@Lauberts1989\endcsname{11}
\expandafter\gdef\csname sourcecode@src2004AJ12816K\endcsname{12}
\expandafter\gdef\csname sourcecode@Skrutskie2006\endcsname{13}
\expandafter\gdef\csname sourcecode@Kamphuis2015\endcsname{14}
\expandafter\gdef\csname sourcecode@Pustilnik2024\endcsname{15}

\expandafter\gdef\csname sourcecode@src2005ApJS160149S\endcsname{18}
\expandafter\gdef\csname sourcecode@src2012MNRAS4202924K\endcsname{19}
\expandafter\gdef\csname sourcecode@src2006AJ1312056W\endcsname{20}
\expandafter\gdef\csname sourcecode@src2002AA38829P\endcsname{22}
\expandafter\gdef\csname sourcecode@src2008MNRAS3861667B\endcsname{21}
\expandafter\gdef\csname sourcecode@src2019ApJ88052A\endcsname{23}
\expandafter\gdef\csname sourcecode@src2004AJ1272031K\endcsname{24}
\expandafter\gdef\csname sourcecode@src2005MNRAS359L53B\endcsname{25}
\expandafter\gdef\csname sourcecode@Chazov2026\endcsname{26}
\expandafter\gdef\csname sourcecode@src2008AA487147V\endcsname{27}
\expandafter\gdef\csname sourcecode@src2025AJ17023N\endcsname{28}
\expandafter\gdef\csname sourcecode@Li2026a\endcsname{29}

\expandafter\gdef\csname sourcecode@src1996ApJS105269H\endcsname{30}
\expandafter\gdef\csname sourcecode@src2005AJ1301593V\endcsname{31}
\expandafter\gdef\csname sourcecode@src2002AA38472M\endcsname{32}
\expandafter\gdef\csname sourcecode@src2003AA405951M\endcsname{33}
\expandafter\gdef\csname sourcecode@Correnti2025\endcsname{36}
\expandafter\gdef\csname sourcecode@Lewis1985\endcsname{35}
\expandafter\gdef\csname sourcecode@Sand2015\endcsname{37}
\expandafter\gdef\csname sourcecode@src2019Ap629S\endcsname{39}
\expandafter\gdef\csname sourcecode@src2004ApJ607202M\endcsname{40}
\expandafter\gdef\csname sourcecode@SDSSDR6\endcsname{41}
\expandafter\gdef\csname sourcecode@src1985AA143216H\endcsname{42}
\expandafter\gdef\csname sourcecode@src1986AAS63323H\endcsname{43}
\expandafter\gdef\csname sourcecode@src1998AAS128459M\endcsname{44}
\expandafter\gdef\csname sourcecode@Haynes2018\endcsname{45}
\expandafter\gdef\csname sourcecode@src2015ApJS21912A\endcsname{46}
\expandafter\gdef\csname sourcecode@src2018ApJ85862K\endcsname{47}
\expandafter\gdef\csname sourcecode@src2025ApJ98958H\endcsname{48}
\expandafter\gdef\csname sourcecode@src2005MNRAS36134D\endcsname{49}
\expandafter\gdef\csname sourcecode@LiDDO1612026\endcsname{50}
\expandafter\gdef\csname sourcecode@src2000AAS14619P\endcsname{51}
\expandafter\gdef\csname sourcecode@src2024MNRAS533925M\endcsname{52}
\expandafter\gdef\csname sourcecode@Karachentsev2024FAST\endcsname{53}
\expandafter\gdef\csname sourcecode@src2002AA38929S\endcsname{54}
\expandafter\gdef\csname sourcecode@src2008ApJ676184T\endcsname{55}
\expandafter\gdef\csname sourcecode@src2005PASA22277J\endcsname{56}
\expandafter\gdef\csname sourcecode@src2009MNRAS399683J\endcsname{57}
\expandafter\gdef\csname sourcecode@src1997ApJ476127Y\endcsname{58}
\expandafter\gdef\csname sourcecode@src1991AA246349B\endcsname{59}
\expandafter\gdef\csname sourcecode@src1996AA309687B\endcsname{60}
\expandafter\gdef\csname sourcecode@src2016AA596A86P\endcsname{61}
\expandafter\gdef\csname sourcecode@src2001AA366428K\endcsname{62}
\expandafter\gdef\csname sourcecode@src2009MNRAS400743K\endcsname{63}
\expandafter\gdef\csname sourcecode@src2000PASP1121008J\endcsname{64}
\expandafter\gdef\csname sourcecode@src1981ApJS47139F\endcsname{65}
\expandafter\gdef\csname sourcecode@src2000AJ1202975S\endcsname{66}
\expandafter\gdef\csname sourcecode@Cannon2014\endcsname{34}
\expandafter\gdef\csname sourcecode@LVG_K2012\endcsname{17}
\expandafter\gdef\csname sourcecode@EDD_legacy\endcsname{6}
\expandafter\gdef\csname sourcecode@UGC_TRGB_inprep\endcsname{38}
\newcommand{\sourcebibnum}[1]{\hyperlink{sourcebib:#1}{\csname sourcecode@#1\endcsname}}
\let\pasaoriginalbibitem\bibitem
\RenewDocumentCommand{\bibitem}{o m}{  \IfNoValueTF{#1}{\pasaoriginalbibitem{#2}}{\pasaoriginalbibitem[#1]{#2}}  \leavevmode\Hy@raisedlink{\hypertarget{sourcebib:#2}{}}}
\renewcommand{\@biblabel}[1]{}
\makeatother
\newcommand{\src}[2]{\textsuperscript{\normalfont\fontsize{6.5}{7.5}\selectfont\csname srcref@#1@#2\endcsname}}

\expandafter\gdef\csname srcref@d@1\endcsname{\sourcebibnum{src1996AAS119499S}}
\expandafter\gdef\csname srcref@k@1\endcsname{\sourcebibnum{RC3}}
\expandafter\gdef\csname srcref@v@1\endcsname{\sourcebibnum{src2003AA401483H}}
\expandafter\gdef\csname srcref@d@2\endcsname{\sourcebibnum{KarachentsevChazov2025}}
\expandafter\gdef\csname srcref@k@2\endcsname{\sourcebibnum{Karachentsev2013}}
\expandafter\gdef\csname srcref@v@2\endcsname{\sourcebibnum{KarachentsevChazov2025}}
\expandafter\gdef\csname srcref@d@3\endcsname{\sourcebibnum{EDD_legacy}}
\expandafter\gdef\csname srcref@k@3\endcsname{\sourcebibnum{Huchra2012}}
\expandafter\gdef\csname srcref@v@3\endcsname{\sourcebibnum{src2011AJ142170H}}
\expandafter\gdef\csname srcref@d@4\endcsname{\sourcebibnum{EDD_legacy}}
\expandafter\gdef\csname srcref@k@4\endcsname{\sourcebibnum{src2000AAS141469H}}
\expandafter\gdef\csname srcref@v@4\endcsname{\sourcebibnum{src2003AA401483H}}
\expandafter\gdef\csname srcref@d@5\endcsname{\sourcebibnum{EDD_legacy}}
\expandafter\gdef\csname srcref@k@5\endcsname{\sourcebibnum{src2010ApJ716792F}}
\expandafter\gdef\csname srcref@v@5\endcsname{\sourcebibnum{src2003AA401483H}}
\expandafter\gdef\csname srcref@d@6\endcsname{\sourcebibnum{EDD_legacy}}
\expandafter\gdef\csname srcref@k@6\endcsname{\sourcebibnum{Lauberts1989}}
\expandafter\gdef\csname srcref@v@6\endcsname{\sourcebibnum{src2004AJ12816K}}
\expandafter\gdef\csname srcref@d@7\endcsname{\sourcebibnum{EDD_legacy}}
\expandafter\gdef\csname srcref@k@7\endcsname{\sourcebibnum{Skrutskie2006}}
\expandafter\gdef\csname srcref@v@7\endcsname{\sourcebibnum{Kamphuis2015}}
\expandafter\gdef\csname srcref@d@8\endcsname{\sourcebibnum{EDD_legacy}}
\expandafter\gdef\csname srcref@k@8\endcsname{\sourcebibnum{Karachentsev2013}}
\expandafter\gdef\csname srcref@v@8\endcsname{\sourcebibnum{Pustilnik2024}}
\expandafter\gdef\csname srcref@d@9\endcsname{\sourcebibnum{Anand2021}}
\expandafter\gdef\csname srcref@k@9\endcsname{\sourcebibnum{LVG_K2012}}
\expandafter\gdef\csname srcref@v@9\endcsname{\sourcebibnum{src2003AA401483H}}
\expandafter\gdef\csname srcref@d@10\endcsname{\sourcebibnum{Anand2021}}
\expandafter\gdef\csname srcref@k@10\endcsname{\sourcebibnum{src2010ApJ716792F}}
\expandafter\gdef\csname srcref@v@10\endcsname{\sourcebibnum{src2005ApJS160149S}}
\expandafter\gdef\csname srcref@d@11\endcsname{\sourcebibnum{EDD_legacy}}
\expandafter\gdef\csname srcref@k@11\endcsname{\sourcebibnum{Karachentsev2013}}
\expandafter\gdef\csname srcref@v@11\endcsname{\sourcebibnum{src2012MNRAS4202924K}}
\expandafter\gdef\csname srcref@d@12\endcsname{\sourcebibnum{Karachentsev2013}}
\expandafter\gdef\csname srcref@k@12\endcsname{\sourcebibnum{Karachentsev2013}}
\expandafter\gdef\csname srcref@v@12\endcsname{\sourcebibnum{src2006AJ1312056W}}
\expandafter\gdef\csname srcref@d@13\endcsname{\sourcebibnum{EDD_legacy}}
\expandafter\gdef\csname srcref@k@13\endcsname{\sourcebibnum{LVG_K2012}}
\expandafter\gdef\csname srcref@v@13\endcsname{\sourcebibnum{src2008MNRAS3861667B}}
\expandafter\gdef\csname srcref@d@14\endcsname{\sourcebibnum{EDD_legacy}}
\expandafter\gdef\csname srcref@k@14\endcsname{\sourcebibnum{src2002AA38829P}}
\expandafter\gdef\csname srcref@v@14\endcsname{\sourcebibnum{src2003AA401483H}}
\expandafter\gdef\csname srcref@d@15\endcsname{\sourcebibnum{src2019ApJ88052A}}
\expandafter\gdef\csname srcref@k@15\endcsname{\sourcebibnum{src2004AJ1272031K}}
\expandafter\gdef\csname srcref@v@15\endcsname{\sourcebibnum{src2005MNRAS359L53B}}
\expandafter\gdef\csname srcref@d@16\endcsname{\sourcebibnum{src2019ApJ88052A}}
\expandafter\gdef\csname srcref@k@16\endcsname{\sourcebibnum{Karachentsev2013}}
\expandafter\gdef\csname srcref@v@16\endcsname{\sourcebibnum{src2005MNRAS359L53B}}
\expandafter\gdef\csname srcref@d@17\endcsname{\sourcebibnum{EDD_legacy}}
\expandafter\gdef\csname srcref@k@17\endcsname{\sourcebibnum{LVG_K2012}}
\expandafter\gdef\csname srcref@v@17\endcsname{\sourcebibnum{Chazov2026}}
\expandafter\gdef\csname srcref@d@18\endcsname{\sourcebibnum{EDD_legacy}}
\expandafter\gdef\csname srcref@k@18\endcsname{\sourcebibnum{src2008AA487147V}}
\expandafter\gdef\csname srcref@v@18\endcsname{\sourcebibnum{src2008MNRAS3861667B}}
\expandafter\gdef\csname srcref@d@19\endcsname{\sourcebibnum{src2025AJ17023N}}
\expandafter\gdef\csname srcref@k@19\endcsname{\sourcebibnum{src2025AJ17023N}}
\expandafter\gdef\csname srcref@v@19\endcsname{\sourcebibnum{src2025AJ17023N}}
\expandafter\gdef\csname srcref@d@20\endcsname{\sourcebibnum{Li2026a}}
\expandafter\gdef\csname srcref@k@20\endcsname{\sourcebibnum{Li2026a}}
\expandafter\gdef\csname srcref@v@20\endcsname{\sourcebibnum{Chazov2026}}
\expandafter\gdef\csname srcref@d@21\endcsname{\sourcebibnum{EDD_legacy}}
\expandafter\gdef\csname srcref@k@21\endcsname{\sourcebibnum{LVG_K2012}}
\expandafter\gdef\csname srcref@v@21\endcsname{\sourcebibnum{src1996ApJS105269H}}
\expandafter\gdef\csname srcref@d@22\endcsname{\sourcebibnum{EDD_legacy}}
\expandafter\gdef\csname srcref@k@22\endcsname{\sourcebibnum{src2005AJ1301593V}}
\expandafter\gdef\csname srcref@v@22\endcsname{\sourcebibnum{src2008MNRAS3861667B}}
\expandafter\gdef\csname srcref@d@23\endcsname{\sourcebibnum{EDD_legacy}}
\expandafter\gdef\csname srcref@k@23\endcsname{\sourcebibnum{src2010ApJ716792F}}
\expandafter\gdef\csname srcref@v@23\endcsname{\sourcebibnum{src2008MNRAS3861667B}}
\expandafter\gdef\csname srcref@d@24\endcsname{\sourcebibnum{Karachentsev2013}}
\expandafter\gdef\csname srcref@k@24\endcsname{\sourcebibnum{src2008AA487147V}}
\expandafter\gdef\csname srcref@v@24\endcsname{\sourcebibnum{src1996ApJS105269H}}
\expandafter\gdef\csname srcref@d@25\endcsname{\sourcebibnum{Karachentsev2013}}
\expandafter\gdef\csname srcref@k@25\endcsname{\sourcebibnum{src2002AA38472M}}
\expandafter\gdef\csname srcref@v@25\endcsname{\sourcebibnum{src2003AA405951M}}
\expandafter\gdef\csname srcref@d@26\endcsname{\sourcebibnum{Cannon2014}}
\expandafter\gdef\csname srcref@k@26\endcsname{\sourcebibnum{src2008AA487147V}}
\expandafter\gdef\csname srcref@v@26\endcsname{\sourcebibnum{Lewis1985}}
\expandafter\gdef\csname srcref@d@27\endcsname{\sourcebibnum{Correnti2025}}
\expandafter\gdef\csname srcref@k@27\endcsname{\sourcebibnum{Karachentsev2013}}
\expandafter\gdef\csname srcref@v@27\endcsname{\sourcebibnum{Correnti2025}}
\expandafter\gdef\csname srcref@d@28\endcsname{\sourcebibnum{EDD_legacy}}
\expandafter\gdef\csname srcref@k@28\endcsname{\sourcebibnum{LVG_K2012}}
\expandafter\gdef\csname srcref@v@28\endcsname{\sourcebibnum{src2004AJ12816K}}
\expandafter\gdef\csname srcref@d@29\endcsname{\sourcebibnum{EDD_legacy}}
\expandafter\gdef\csname srcref@k@29\endcsname{\sourcebibnum{src2010ApJ716792F}}
\expandafter\gdef\csname srcref@v@29\endcsname{\sourcebibnum{src2003AA401483H}}
\expandafter\gdef\csname srcref@d@30\endcsname{\sourcebibnum{Sand2015}}
\expandafter\gdef\csname srcref@k@30\endcsname{\sourcebibnum{Sand2015}}
\expandafter\gdef\csname srcref@v@30\endcsname{\sourcebibnum{Sand2015}}
\expandafter\gdef\csname srcref@d@31\endcsname{\sourcebibnum{UGC_TRGB_inprep}}
\expandafter\gdef\csname srcref@k@31\endcsname{\sourcebibnum{src2005AJ1301593V}}
\expandafter\gdef\csname srcref@v@31\endcsname{\sourcebibnum{src2008MNRAS3861667B}}
\expandafter\gdef\csname srcref@d@32\endcsname{\sourcebibnum{UGC_TRGB_inprep}}
\expandafter\gdef\csname srcref@k@32\endcsname{\sourcebibnum{src2025AJ17023N}}
\expandafter\gdef\csname srcref@v@32\endcsname{\sourcebibnum{src2025AJ17023N}}
\expandafter\gdef\csname srcref@d@33\endcsname{\sourcebibnum{Karachentsev2013}}
\expandafter\gdef\csname srcref@k@33\endcsname{\sourcebibnum{src2019Ap629S}}
\expandafter\gdef\csname srcref@v@33\endcsname{\sourcebibnum{src2004ApJ607202M}}
\expandafter\gdef\csname srcref@d@34\endcsname{\sourcebibnum{Karachentsev2013}}
\expandafter\gdef\csname srcref@k@34\endcsname{\sourcebibnum{SDSSDR6}}
\expandafter\gdef\csname srcref@v@34\endcsname{\sourcebibnum{SDSSDR6}}
\expandafter\gdef\csname srcref@d@35\endcsname{\sourcebibnum{EDD_legacy}}
\expandafter\gdef\csname srcref@k@35\endcsname{\sourcebibnum{src2008AA487147V}}
\expandafter\gdef\csname srcref@v@35\endcsname{\sourcebibnum{src1985AA143216H}}
\expandafter\gdef\csname srcref@d@36\endcsname{\sourcebibnum{EDD_legacy}}
\expandafter\gdef\csname srcref@k@36\endcsname{\sourcebibnum{src2005AJ1301593V}}
\expandafter\gdef\csname srcref@v@36\endcsname{\sourcebibnum{src1986AAS63323H}}
\expandafter\gdef\csname srcref@d@37\endcsname{\sourcebibnum{EDD_legacy}}
\expandafter\gdef\csname srcref@k@37\endcsname{\sourcebibnum{src2010ApJ716792F}}
\expandafter\gdef\csname srcref@v@37\endcsname{\sourcebibnum{src2008MNRAS3861667B}}
\expandafter\gdef\csname srcref@d@38\endcsname{\sourcebibnum{EDD_legacy}}
\expandafter\gdef\csname srcref@k@38\endcsname{\sourcebibnum{src1998AAS128459M}}
\expandafter\gdef\csname srcref@v@38\endcsname{\sourcebibnum{src2003AA401483H}}
\expandafter\gdef\csname srcref@d@39\endcsname{\sourcebibnum{Karachentsev2013}}
\expandafter\gdef\csname srcref@k@39\endcsname{\sourcebibnum{Karachentsev2013}}
\expandafter\gdef\csname srcref@v@39\endcsname{\sourcebibnum{Haynes2018}}
\expandafter\gdef\csname srcref@d@40\endcsname{\sourcebibnum{Karachentsev2013}}
\expandafter\gdef\csname srcref@k@40\endcsname{\sourcebibnum{Skrutskie2006}}
\expandafter\gdef\csname srcref@v@40\endcsname{\sourcebibnum{src2015ApJS21912A}}
\expandafter\gdef\csname srcref@d@41\endcsname{\sourcebibnum{src2018ApJ85862K}}
\expandafter\gdef\csname srcref@k@41\endcsname{\sourcebibnum{src2000AAS141469H}}
\expandafter\gdef\csname srcref@v@41\endcsname{\sourcebibnum{src2008MNRAS3861667B}}
\expandafter\gdef\csname srcref@d@42\endcsname{\sourcebibnum{src2018ApJ85862K}}
\expandafter\gdef\csname srcref@k@42\endcsname{\sourcebibnum{Huchra2012}}
\expandafter\gdef\csname srcref@v@42\endcsname{\sourcebibnum{Karachentsev2013}}
\expandafter\gdef\csname srcref@d@43\endcsname{\sourcebibnum{Anand2021}}
\expandafter\gdef\csname srcref@k@43\endcsname{\sourcebibnum{src2025ApJ98958H}}
\expandafter\gdef\csname srcref@v@43\endcsname{\sourcebibnum{src2003AA401483H}}
\expandafter\gdef\csname srcref@d@44\endcsname{\sourcebibnum{Karachentsev2013}}
\expandafter\gdef\csname srcref@k@44\endcsname{\sourcebibnum{Skrutskie2006}}
\expandafter\gdef\csname srcref@v@44\endcsname{\sourcebibnum{src2011AJ142170H}}
\expandafter\gdef\csname srcref@d@45\endcsname{\sourcebibnum{Karachentsev2013}}
\expandafter\gdef\csname srcref@k@45\endcsname{\sourcebibnum{src2000AAS141469H}}
\expandafter\gdef\csname srcref@v@45\endcsname{\sourcebibnum{src2011AJ142170H}}
\expandafter\gdef\csname srcref@d@46\endcsname{\sourcebibnum{src2018ApJ85862K}}
\expandafter\gdef\csname srcref@k@46\endcsname{\sourcebibnum{Karachentsev2013}}
\expandafter\gdef\csname srcref@v@46\endcsname{\sourcebibnum{src2005MNRAS36134D}}
\expandafter\gdef\csname srcref@d@47\endcsname{\sourcebibnum{src2018ApJ85862K}}
\expandafter\gdef\csname srcref@k@47\endcsname{\sourcebibnum{src2010ApJ716792F}}
\expandafter\gdef\csname srcref@v@47\endcsname{\sourcebibnum{src2004AJ12816K}}
\expandafter\gdef\csname srcref@d@48\endcsname{\sourcebibnum{LiDDO1612026}}
\expandafter\gdef\csname srcref@k@48\endcsname{\sourcebibnum{src2000AAS14619P}}
\expandafter\gdef\csname srcref@v@48\endcsname{\sourcebibnum{src2024MNRAS533925M}}
\expandafter\gdef\csname srcref@d@49\endcsname{\sourcebibnum{EDD_legacy}}
\expandafter\gdef\csname srcref@k@49\endcsname{\sourcebibnum{Huchra2012}}
\expandafter\gdef\csname srcref@v@49\endcsname{\sourcebibnum{src2005ApJS160149S}}
\expandafter\gdef\csname srcref@d@50\endcsname{\sourcebibnum{Karachentsev2024FAST}}
\expandafter\gdef\csname srcref@k@50\endcsname{\sourcebibnum{src2025AJ17023N}}
\expandafter\gdef\csname srcref@v@50\endcsname{\sourcebibnum{src2025AJ17023N}}
\expandafter\gdef\csname srcref@d@51\endcsname{\sourcebibnum{EDD_legacy}}
\expandafter\gdef\csname srcref@k@51\endcsname{\sourcebibnum{src2010ApJ716792F}}
\expandafter\gdef\csname srcref@v@51\endcsname{\sourcebibnum{src2002AA38929S}}
\expandafter\gdef\csname srcref@d@52\endcsname{\sourcebibnum{EDD_legacy}}
\expandafter\gdef\csname srcref@k@52\endcsname{\sourcebibnum{src2005AJ1301593V}}
\expandafter\gdef\csname srcref@v@52\endcsname{\sourcebibnum{src2008MNRAS3861667B}}
\expandafter\gdef\csname srcref@d@53\endcsname{\sourcebibnum{Karachentsev2013}}
\expandafter\gdef\csname srcref@k@53\endcsname{\sourcebibnum{Skrutskie2006}}
\expandafter\gdef\csname srcref@v@53\endcsname{\sourcebibnum{src2008ApJ676184T}}
\expandafter\gdef\csname srcref@d@54\endcsname{\sourcebibnum{Karachentsev2013}}
\expandafter\gdef\csname srcref@k@54\endcsname{\sourcebibnum{src2005PASA22277J}}
\expandafter\gdef\csname srcref@v@54\endcsname{\sourcebibnum{src2009MNRAS399683J}}
\expandafter\gdef\csname srcref@d@55\endcsname{\sourcebibnum{Karachentsev2013}}
\expandafter\gdef\csname srcref@k@55\endcsname{\sourcebibnum{Karachentsev2013}}
\expandafter\gdef\csname srcref@v@55\endcsname{\sourcebibnum{Karachentsev2013}}
\expandafter\gdef\csname srcref@d@56\endcsname{\sourcebibnum{Karachentsev2013}}
\expandafter\gdef\csname srcref@k@56\endcsname{\sourcebibnum{Karachentsev2013}}
\expandafter\gdef\csname srcref@v@56\endcsname{\sourcebibnum{Chazov2026}}
\expandafter\gdef\csname srcref@d@57\endcsname{\sourcebibnum{Anand2021}}
\expandafter\gdef\csname srcref@k@57\endcsname{\sourcebibnum{Huchra2012}}
\expandafter\gdef\csname srcref@v@57\endcsname{\sourcebibnum{src1997ApJ476127Y}}
\expandafter\gdef\csname srcref@d@58\endcsname{\sourcebibnum{Anand2021}}
\expandafter\gdef\csname srcref@k@58\endcsname{\sourcebibnum{Huchra2012}}
\expandafter\gdef\csname srcref@v@58\endcsname{\sourcebibnum{src1991AA246349B}}
\expandafter\gdef\csname srcref@d@59\endcsname{\sourcebibnum{Karachentsev2013}}
\expandafter\gdef\csname srcref@k@59\endcsname{\sourcebibnum{src2010ApJ716792F}}
\expandafter\gdef\csname srcref@v@59\endcsname{\sourcebibnum{src1996AA309687B}}
\expandafter\gdef\csname srcref@d@60\endcsname{\sourcebibnum{Karachentsev2013}}
\expandafter\gdef\csname srcref@k@60\endcsname{\sourcebibnum{Skrutskie2006}}
\expandafter\gdef\csname srcref@v@60\endcsname{\sourcebibnum{src2003AA401483H}}
\expandafter\gdef\csname srcref@d@61\endcsname{\sourcebibnum{Karachentsev2013}}
\expandafter\gdef\csname srcref@k@61\endcsname{\sourcebibnum{Skrutskie2006}}
\expandafter\gdef\csname srcref@v@61\endcsname{\sourcebibnum{src2016AA596A86P}}
\expandafter\gdef\csname srcref@d@62\endcsname{\sourcebibnum{Anand2021}}
\expandafter\gdef\csname srcref@k@62\endcsname{\sourcebibnum{Karachentsev2013}}
\expandafter\gdef\csname srcref@v@62\endcsname{\sourcebibnum{src2001AA366428K}}
\expandafter\gdef\csname srcref@d@63\endcsname{\sourcebibnum{Anand2021}}
\expandafter\gdef\csname srcref@k@63\endcsname{\sourcebibnum{src2010ApJ716792F}}
\expandafter\gdef\csname srcref@v@63\endcsname{\sourcebibnum{src2009MNRAS400743K}}
\expandafter\gdef\csname srcref@d@64\endcsname{\sourcebibnum{Anand2021}}
\expandafter\gdef\csname srcref@k@64\endcsname{\sourcebibnum{src1998AAS128459M}}
\expandafter\gdef\csname srcref@v@64\endcsname{\sourcebibnum{src2009MNRAS400743K}}
\expandafter\gdef\csname srcref@d@65\endcsname{\sourcebibnum{Anand2021}}
\expandafter\gdef\csname srcref@k@65\endcsname{\sourcebibnum{src2000PASP1121008J}}
\expandafter\gdef\csname srcref@v@65\endcsname{\sourcebibnum{src1981ApJS47139F}}
\expandafter\gdef\csname srcref@d@66\endcsname{\sourcebibnum{Li2026a}}
\expandafter\gdef\csname srcref@k@66\endcsname{\sourcebibnum{Skrutskie2006}}
\expandafter\gdef\csname srcref@v@66\endcsname{\sourcebibnum{src1986AAS63323H}}
\expandafter\gdef\csname srcref@d@67\endcsname{\sourcebibnum{Anand2021}}
\expandafter\gdef\csname srcref@k@67\endcsname{\sourcebibnum{src2010ApJ716792F}}
\expandafter\gdef\csname srcref@v@67\endcsname{\sourcebibnum{src2000AJ1202975S}}
\expandafter\gdef\csname srcref@d@68\endcsname{\sourcebibnum{Anand2021}}
\expandafter\gdef\csname srcref@k@68\endcsname{\sourcebibnum{Karachentsev2013}}
\expandafter\gdef\csname srcref@v@68\endcsname{\sourcebibnum{src2000AJ1202975S}}
\expandafter\gdef\csname srcref@d@69\endcsname{\sourcebibnum{Anand2021}}
\expandafter\gdef\csname srcref@k@69\endcsname{\sourcebibnum{src2010ApJ716792F}}
\expandafter\gdef\csname srcref@v@69\endcsname{\sourcebibnum{src2008MNRAS3861667B}}
\expandafter\gdef\csname srcref@d@70\endcsname{\sourcebibnum{Anand2021}}
\expandafter\gdef\csname srcref@k@70\endcsname{\sourcebibnum{src1998AAS128459M}}
\expandafter\gdef\csname srcref@v@70\endcsname{\sourcebibnum{src2008MNRAS3861667B}}
\expandafter\gdef\csname srcref@d@71\endcsname{\sourcebibnum{Anand2021}}
\expandafter\gdef\csname srcref@k@71\endcsname{\sourcebibnum{src2010ApJ716792F}}
\expandafter\gdef\csname srcref@v@71\endcsname{\sourcebibnum{src2008MNRAS3861667B}}
\jnlPage{1}{\pageref{LastPage}} \jnlDoiYr{} \renewcommand{\doitext}{} \cpr{}
\renewcommand{\correshead}{Author for correspondence:}
\renewcommand{\citearthead}{}
\renewcommand{\copyright}{}
\makeatletter
\patchcmd{\ps@myplain}{ (\@jnlDoiYr),}{,}{}{}
\patchcmd{\ps@myplain}{ (\@jnlDoiYr),}{,}{}{}
\makeatother

\newlength{\CatA}\newlength{\CatB}\newlength{\CatSrcWidth}\newlength{\CatPMWidth}
\newcommand{\CatInt}[2]{\begingroup\settowidth{\CatA}{$#1$}\makebox[\CatA][r]{$#2$}\endgroup}
\newcommand{\CatDec}[4]{\begingroup\settowidth{\CatA}{$#1$}\settowidth{\CatB}{$.#2$}\makebox[\CatA][r]{$#3$}\makebox[\CatB][l]{$.#4$}\endgroup}
\newcommand{\CatErrInt}[2]{\begingroup\settowidth{\CatA}{$#1$}\makebox[\CatA][l]{$#2$}\endgroup}
\newcommand{\CatErrDec}[4]{\begingroup\settowidth{\CatA}{$#1.#2$}\makebox[\CatA][l]{$#3.#4$}\endgroup}
\newcommand{\CatPM}{\makebox[\CatPMWidth][c]{$\pm$}}
\newcommand{\CatKFlag}{\llap{\textsuperscript{*}\kern0.7pt}}
\newcommand{\CatSource}[1]{\makebox[\CatSrcWidth][l]{\hspace{0.6pt}#1}}
\newcommand{\CatCoord}[2]{\rule[-8.5pt]{0pt}{19pt}$\vcenter{\hbox{\shortstack{$#1$\\$#2$}}}$}
\newcommand{\CatSetup}{\normalfont\rmfamily\fontsize{9.5}{13.5}\selectfont\setlength{\tabcolsep}{1.5pt}\renewcommand{\arraystretch}{1.08}\settowidth{\CatSrcWidth}{\hspace{0.6pt}\textsuperscript{\normalfont\fontsize{6.5}{7.5}\selectfont 69}}\settowidth{\CatPMWidth}{$\,\pm\,$}}
\newcommand{\CatCell}[3]{\makebox[\csname CatWidth#1\endcsname][#2]{#3}}
\newcommand{\CatHead}[3]{\shortstack[#1]{\raisebox{0pt}[7pt][2pt]{#2}\\\raisebox{0pt}[8pt][2pt]{#3}}}
\expandafter\def\csname CatWidth0\endcsname{68.74270pt}
\expandafter\def\csname CatWidth1\endcsname{35.88908pt}
\expandafter\def\csname CatWidth2\endcsname{34.36418pt}
\expandafter\def\csname CatWidth3\endcsname{32.19478pt}
\expandafter\def\csname CatWidth4\endcsname{28.31342pt}
\expandafter\def\csname CatWidth5\endcsname{50.72476pt}
\expandafter\def\csname CatWidth6\endcsname{24.27779pt}
\expandafter\def\csname CatWidth7\endcsname{66.63231pt}
\expandafter\def\csname CatWidth8\endcsname{24.27779pt}
\expandafter\def\csname CatWidth9\endcsname{22.16705pt}
\expandafter\def\csname CatWidth10\endcsname{49.61108pt}
\expandafter\def\csname CatWidth11\endcsname{41.38846pt}
\makeatletter
\newcommand{\CatContinuation}{\begingroup\raggedright\normalsize\@maketablecaption{\tablename\ \thetable\ (continued).\ }{Candidate dwarf-galaxy associations in the Local Volume.}\par\endgroup}
\makeatother
\newcommand{\CatTopRule}{\noalign{\hrule height .5pt\vskip 2pt}}
\newcommand{\CatMidRule}{\noalign{\vskip 2pt\hrule height .3pt\vskip 2pt}}
\newcommand{\CatBottomRule}{\noalign{\vskip 2pt\hrule height .5pt}}
\begin{document}
% Title, authors, abstract and keywords
\lefttitle{Multiple dwarf galaxy systems}
\righttitle{Kozyrev and Karachentsev}
\articletitt{Research Paper}
\title{Multiple dwarf galaxy systems in the Local Volume}
\author{Kirill A. Kozyrev\,\orcidlink{0009-0007-9857-8749}}
\author{Igor D. Karachentsev\,\orcidlink{0000-0003-0307-4366}}
\affil{Special Astrophysical Observatory, Russian Academy of Sciences, Nizhnii Arkhyz, 369167, Russia}
\corresp{Kirill A. Kozyrev, \href{mailto:kozyrev.astro@gmail.com}{kozyrev.astro@gmail.com}}
\hypersetup{pdfauthor={Kirill A. Kozyrev; Igor D. Karachentsev},pdftitle={Multiple dwarf galaxy systems in the Local Volume}}
\citeauth{}
\begin{abstract}
The wealth of observational data on galaxy distances and radial velocities in the Local Volume allows us to study the dynamical properties of multiple dwarf galaxy systems. For dwarfs with $L_K<10^9\,L_\odot$, we present 23 candidate associations of 56 galaxies, including 16 pairs, and seven additional dwarf subsystems in larger groups. In the principal sample the projected separations range from 2.7 to 609 kpc, with a median of 64 kpc. The median absolute difference in radial velocities is $31\,\mathrm{km\,s^{-1}}$. The characteristic crossing-time scale and median projected orbital mass are 2.0 Gyr and $4.5\times10^{10}\,M_\odot$, respectively. The median ratio of the projected orbital mass to the $K$-band luminosity of the primary is 123 in solar units. Of particular interest is the large extent of some associations in comparison with the expected dimensions of dwarf galaxy haloes. For 11 of the 33 principal galaxy pairs, the projected separation exceeds twice the inferred halo radius of the primary under both adopted stellar-to-halo mass relations. In the full volumes of three IllustrisTNG simulations, 87--90\% of the additional dwarf--dwarf links found by replacing galaxy luminosities with bound subhalo masses in the tidal criterion connect galaxies in distinct friends-of-friends groups. For 51 selected central dwarfs in TNG50-1, the inclusion of companions from other groups raises the median ratio of projected orbital mass to catalogue halo mass from 0.25 to 1.25 when only peculiar velocities are considered. The mean fraction of viewing directions in which the projected mass exceeds the catalogue mass increases from 15 to 56\%. The large orbital masses of some nearby dwarf associations may reflect galaxy motions on scales well beyond the boundaries of individual dark matter haloes.

\end{abstract}
\begin{keywords}
Dwarf galaxies, Galaxy dark matter halos, Galaxy distances,
Galaxy dynamics, Galaxy groups, Galaxy pairs
\end{keywords}
\maketitle
\endgroup
\section{Introduction}

In the standard $\Lambda$CDM model, galaxies and their systems grow through the hierarchical assembly of dark matter haloes, accompanied by the accretion and merging of galaxies. Much of the observational material on dwarf kinematics concerns satellites of the Milky Way and other luminous galaxies. Data on systems consisting of dwarf galaxies themselves remain scarce. Their abundance and dynamical state are still poorly known, and their study offers an opportunity to examine hierarchical clustering at small mass scales.

The Local Volume (LV) is well suited to this study. The Updated Nearby Galaxy Catalog \pasacitep{Karachentsev2013}, maintained as the Local Volume Galaxy Database (LVGDB, \url{https://www.sao.ru/lv/lvgdb/}), contains 1678 galaxies in its June 2026 version. Distances to dwarfs can be measured from the tip of the red giant branch (TRGB, \citealt{Lee1993,Anand2021}) or, for galaxies of sufficiently smooth structure, by surface-brightness fluctuations \pasacitep{Tonry2001,Carlsten2022}. H\,I and optical spectra provide radial velocities. Errors in individual distances, particularly those inferred from rotation, group membership or local flows, can be comparable to the line-of-sight extent of the associations.

As noted by \pasacitet{Tully1987,Tully2005} and \pasacitet{Tully2002}, dwarf galaxies outside the satellite systems of luminous galaxies are distributed unevenly in the LV. \pasacitet{Tully2006} described loose associations around NGC~784, DDO~47, NGC~3109 and NGC~4214, extending over several hundred kiloparsecs. Further data on nearby systems were presented by \pasacitet{KarachentsevMakarov2008} and \pasacitet{MakarovUklein2012}. \pasacitet{KarachentsevKashibadze2021} estimated projected masses for 14 multiple dwarf systems, partly overlapping the sample of \pasacitet{Tully2006}. Their large dynamical mass-to-light ratios raise the question of whether the projected kinematics reflect the mass of a single halo. Spectroscopic searches \pasacitep{Stierwalt2017} and recent H\,I and optical surveys \pasacitep{KarachentsevMore2025,Paudel2026,Micic2026,Yuan2026} have enlarged the observational material.

We adopt a $K$-band luminosity limit of $\log_{10}(L_K/L_\odot)<9$ for dwarf galaxies. The chosen threshold lies between the luminosities of the Large Magellanic Cloud ($\log_{10}(L_K/L_\odot)=9.42$) and the Small Magellanic Cloud ($\log_{10}(L_K/L_\odot)=8.85$). This criterion excludes many of the more luminous galaxies with spiral structure.

In LVGDB the neighbour with the largest estimated tidal contribution is termed the main disturber (MD). The usual tidal index assumes a mass proportional to $K$-band luminosity, although the projected mass-to-light ratios of dwarfs are generally higher than those of luminous galaxies \pasacitep{KarachentsevKashibadze2021}. Different mass weights may change the MD. The satellite systems of ELVES-Dwarf \pasacitep{Li2026a,Li2026b}, identified through deep imaging and distance measurements, provide a useful comparison with the tidal selection. The initial host selection of \pasacitet{Li2026b} spans $8<\log_{10}(L_{K_s}/L_\odot)<10$. Their sample includes spiral galaxies such as NGC~45, NGC~1313 and NGC~5068, with luminosities above the upper limit of $L_K=10^9\,L_\odot$ adopted here.

Simulations show that dwarf associations may occupy one or several distinct haloes \pasacitep{Yaryura2020,Yaryura2023}. Projection affects the inferred multiplicity of field dwarfs \pasacitep{Besla2018}, and even close satellite pairs around the Milky Way and M31 may have different dynamical histories \pasacitep{Julio2026}.

We use the revised TRGB calibration of the Extragalactic Distance Database (EDD) and recent individual measurements to examine nearby dwarf associations and subsystems in larger groups. We compare their satellite assignments with ELVES-Dwarf. In IllustrisTNG we examine the strength and halo membership of links selected by different mass weights and the effect of distant companions on orbital masses.
\section{Data and methods}
\label{sec:sample}
\label{sec:methods}

\begin{table*}[p]
\centering
\caption[Candidate dwarf-galaxy associations in the Local Volume]{Candidate dwarf-galaxy associations in the Local Volume.}\label{tab:main}
\vspace{4pt}
{\CatSetup
\begin{tabular}{@{}cccc@{\hspace{4.5pt}}ccc@{\hspace{4.5pt}}ccccc@{}}
\CatTopRule
\CatCell{0}{l}{\CatHead{l}{Name}{}} & \CatCell{1}{c}{\CatHead{c}{RA/Dec}{(J2000)}} & \CatCell{2}{c}{\CatHead{c}{$D$}{(Mpc)}\hspace{\CatSrcWidth}} & \CatCell{3}{l}{\CatHead{l}{Method}{}} & \CatCell{4}{c}{\CatHead{c}{$\log L_K$}{}} & \CatCell{5}{c}{\CatHead{c}{$V_h$}{(km s$^{-1}$)}\hspace{\CatSrcWidth}} & \CatCell{6}{c}{\CatHead{c}{$\Theta_1$}{}} & \CatCell{7}{l}{\CatHead{l}{MD}{}} & \CatCell{8}{c}{\CatHead{c}{$\Theta_j$}{}} & \CatCell{9}{c}{\CatHead{c}{$R_p$}{(kpc)}} & \CatCell{10}{c}{\CatHead{c}{$\Delta V$}{(km s$^{-1}$)}} & \CatCell{11}{c}{\CatHead{c}{$M_p$}{($10^{10}M_\odot$)}}\\
\CatMidRule
\CatCell{0}{l}{DDO 013} & \CatCell{1}{c}{\CatCoord{014009.6}{+155417}} & \CatCell{2}{c}{\CatDec{00}{00}{9}{04}\CatSource{\src{d}{1}}} & \CatCell{3}{l}{BS} & \CatCell{4}{c}{\CatKFlag\CatDec{0}{00}{8}{53}\CatSource{\src{k}{1}}} & \CatCell{5}{c}{\CatInt{-000}{631}\CatPM \CatErrInt{00}{1}\CatSource{\src{v}{1}}} & \CatCell{6}{c}{\CatDec{-0}{00}{-0}{55}} & \CatCell{7}{l}{NGC 628} & \CatCell{8}{c}{\CatDec{-0}{00}{-0}{81}} &  &  & \\
\CatCell{0}{l}{dw 0136+1628} & \CatCell{1}{c}{\CatCoord{013620.2}{+162812}} & \CatCell{2}{c}{\CatDec{00}{00}{9}{10}\CatSource{\src{d}{2}}} & \CatCell{3}{l}{NAM} & \CatCell{4}{c}{\CatKFlag\CatDec{0}{00}{7}{72}\CatSource{\src{k}{2}}} & \CatCell{5}{c}{\CatInt{-000}{550}\CatPM \CatErrInt{00}{60}\CatSource{\src{v}{2}}} & \CatCell{6}{c}{\CatDec{-0}{00}{-0}{21}} & \CatCell{7}{l}{DDO 13} &  & \CatCell{9}{c}{\CatDec{000}{0}{170}{1}} & \CatCell{10}{c}{\CatInt{-000}{-81}\CatPM \CatErrDec{00}{0}{60}{0}} & \CatCell{11}{c}{\CatDec{000}{00000}{132}{15}}\\
\addlinespace[2pt]
\CatCell{0}{l}{NGC 784} & \CatCell{1}{c}{\CatCoord{020116.8}{+285037}} & \CatCell{2}{c}{\CatDec{00}{00}{5}{26}\CatSource{\src{d}{3}}} & \CatCell{3}{l}{TRGB} & \CatCell{4}{c}{\CatDec{0}{00}{8}{65}\CatSource{\src{k}{3}}} & \CatCell{5}{c}{\CatInt{-000}{193}\CatPM \CatErrInt{00}{1}\CatSource{\src{v}{3}}} & \CatCell{6}{c}{\CatDec{-0}{00}{-1}{20}} & \CatCell{7}{l}{Maffei 2} & \CatCell{8}{c}{\CatDec{-0}{00}{-0}{63}} &  &  & \\
\CatCell{0}{l}{KK 16} & \CatCell{1}{c}{\CatCoord{015520.6}{+275715}} & \CatCell{2}{c}{\CatDec{00}{00}{5}{50}\CatSource{\src{d}{4}}} & \CatCell{3}{l}{TRGB} & \CatCell{4}{c}{\CatKFlag\CatDec{0}{00}{7}{33}\CatSource{\src{k}{4}}} & \CatCell{5}{c}{\CatInt{-000}{207}\CatPM \CatErrInt{00}{1}\CatSource{\src{v}{4}}} & \CatCell{6}{c}{\CatDec{-0}{00}{-0}{71}} & \CatCell{7}{l}{NGC 784} &  & \CatCell{9}{c}{\CatDec{000}{0}{145}{0}} & \CatCell{10}{c}{\CatInt{-000}{+14}\CatPM \CatErrDec{00}{0}{1}{4}} & \CatCell{11}{c}{\CatDec{000}{00000}{3}{37}}\\
\CatCell{0}{l}{KK 17} & \CatCell{1}{c}{\CatCoord{020009.9}{+284957}} & \CatCell{2}{c}{\CatDec{00}{00}{4}{91}\CatSource{\src{d}{5}}} & \CatCell{3}{l}{TRGB} & \CatCell{4}{c}{\CatDec{0}{00}{7}{00}\CatSource{\src{k}{5}}} & \CatCell{5}{c}{\CatInt{-000}{168}\CatPM \CatErrInt{00}{2}\CatSource{\src{v}{5}}} & \CatCell{6}{c}{\CatDec{-0}{00}{-0}{96}} & \CatCell{7}{l}{NGC 784} &  & \CatCell{9}{c}{\CatDec{000}{0}{22}{4}} & \CatCell{10}{c}{\CatInt{-000}{-25}\CatPM \CatErrDec{00}{0}{2}{2}} & \CatCell{11}{c}{\CatDec{000}{00000}{1}{66}}\\
\addlinespace[2pt]
\CatCell{0}{l}{ESO 154-023} & \CatCell{1}{c}{\CatCoord{025650.4}{-543423}} & \CatCell{2}{c}{\CatDec{00}{00}{5}{74}\CatSource{\src{d}{6}}} & \CatCell{3}{l}{TRGB} & \CatCell{4}{c}{\CatKFlag\CatDec{0}{00}{8}{91}\CatSource{\src{k}{6}}} & \CatCell{5}{c}{\CatInt{-000}{574}\CatPM \CatErrInt{00}{2}\CatSource{\src{v}{6}}} & \CatCell{6}{c}{\CatDec{-0}{00}{-1}{69}} & \CatCell{7}{l}{NGC 1311} & \CatCell{8}{c}{\CatDec{-0}{00}{-0}{47}} &  &  & \\
\CatCell{0}{l}{NGC 1311} & \CatCell{1}{c}{\CatCoord{032007.4}{-521106}} & \CatCell{2}{c}{\CatDec{00}{00}{5}{41}\CatSource{\src{d}{7}}} & \CatCell{3}{l}{TRGB} & \CatCell{4}{c}{\CatDec{0}{00}{8}{41}\CatSource{\src{k}{7}}} & \CatCell{5}{c}{\CatInt{-000}{568}\CatPM \CatErrInt{00}{5}\CatSource{\src{v}{7}}} & \CatCell{6}{c}{\CatDec{-0}{00}{-1}{19}} & \CatCell{7}{l}{ESO 154-023} &  & \CatCell{9}{c}{\CatDec{000}{0}{422}{0}} & \CatCell{10}{c}{\CatInt{-000}{-6}\CatPM \CatErrDec{00}{0}{5}{4}} & \CatCell{11}{c}{\CatDec{000}{00000}{1}{80}}\\
\CatCell{0}{l}{ESO 199-007} & \CatCell{1}{c}{\CatCoord{025804.1}{-492257}} & \CatCell{2}{c}{\CatDec{00}{00}{5}{88}\CatSource{\src{d}{8}}} & \CatCell{3}{l}{TRGB} & \CatCell{4}{c}{\CatKFlag\CatDec{0}{00}{7}{25}\CatSource{\src{k}{8}}} & \CatCell{5}{c}{\CatInt{-000}{623}\CatPM \CatErrInt{00}{15}\CatSource{\src{v}{8}}} & \CatCell{6}{c}{\CatDec{-0}{00}{-1}{28}} & \CatCell{7}{l}{ESO 154-023} &  & \CatCell{9}{c}{\CatDec{000}{0}{520}{3}} & \CatCell{10}{c}{\CatInt{-000}{+49}\CatPM \CatErrDec{00}{0}{15}{1}} & \CatCell{11}{c}{\CatDec{000}{00000}{147}{94}}\\
\addlinespace[2pt]
\CatCell{0}{l}{UGC 02716} & \CatCell{1}{c}{\CatCoord{032407.2}{+174515}} & \CatCell{2}{c}{\CatDec{00}{00}{6}{51}\CatSource{\src{d}{9}}} & \CatCell{3}{l}{TRGB} & \CatCell{4}{c}{\CatDec{0}{00}{8}{36}\CatSource{\src{k}{9}}} & \CatCell{5}{c}{\CatInt{-000}{381}\CatPM \CatErrInt{00}{1}\CatSource{\src{v}{9}}} & \CatCell{6}{c}{\CatDec{-0}{00}{-1}{74}} & \CatCell{7}{l}{Maffei 2} & \CatCell{8}{c}{\CatDec{-0}{00}{-1}{61}} &  &  & \\
\CatCell{0}{l}{UGC 02684} & \CatCell{1}{c}{\CatCoord{032023.7}{+171742}} & \CatCell{2}{c}{\CatDec{00}{00}{6}{92}\CatSource{\src{d}{10}}} & \CatCell{3}{l}{TRGB} & \CatCell{4}{c}{\CatDec{0}{00}{7}{63}\CatSource{\src{k}{10}}} & \CatCell{5}{c}{\CatInt{-000}{350}\CatPM \CatErrInt{00}{4}\CatSource{\src{v}{10}}} & \CatCell{6}{c}{\CatDec{-0}{00}{-1}{51}} & \CatCell{7}{l}{UGC 2716} &  & \CatCell{9}{c}{\CatDec{000}{0}{113}{6}} & \CatCell{10}{c}{\CatInt{-000}{-31}\CatPM \CatErrDec{00}{0}{4}{1}} & \CatCell{11}{c}{\CatDec{000}{00000}{12}{93}}\\
\addlinespace[2pt]
\CatCell{0}{l}{ESO 121-020} & \CatCell{1}{c}{\CatCoord{061554.5}{-574335}} & \CatCell{2}{c}{\CatDec{00}{00}{5}{93}\CatSource{\src{d}{11}}} & \CatCell{3}{l}{TRGB} & \CatCell{4}{c}{\CatKFlag\CatDec{0}{00}{7}{76}\CatSource{\src{k}{11}}} & \CatCell{5}{c}{\CatInt{-000}{587}\CatPM \CatErrInt{00}{2}\CatSource{\src{v}{11}}} & \CatCell{6}{c}{\CatDec{-0}{00}{-0}{63}} & \CatCell{7}{l}{LV 0616-5745} & \CatCell{8}{c}{\CatDec{-0}{00}{-2}{18}} &  &  & \\
\CatCell{0}{l}{LV J0616-5745} & \CatCell{1}{c}{\CatCoord{061609.2}{-574555}} & \CatCell{2}{c}{\CatDec{00}{00}{5}{93}\CatSource{\src{d}{12}}} & \CatCell{3}{l}{mem} & \CatCell{4}{c}{\CatKFlag\CatDec{0}{00}{7}{05}\CatSource{\src{k}{12}}} & \CatCell{5}{c}{\CatInt{-000}{554}\CatPM \CatErrInt{00}{4}\CatSource{\src{v}{12}}} & \CatCell{6}{c}{\CatDec{-0}{00}{0}{08}} & \CatCell{7}{l}{ESO 121-020} &  & \CatCell{9}{c}{\CatDec{000}{0}{5}{3}} & \CatCell{10}{c}{\CatInt{-000}{-33}\CatPM \CatErrDec{00}{0}{4}{5}} & \CatCell{11}{c}{\CatDec{000}{00000}{0}{68}}\\
\addlinespace[2pt]
\CatCell{0}{l}{ESO 490-017} & \CatCell{1}{c}{\CatCoord{063756.6}{-255959}} & \CatCell{2}{c}{\CatDec{00}{00}{6}{20}\CatSource{\src{d}{13}}} & \CatCell{3}{l}{TRGB} & \CatCell{4}{c}{\CatDec{0}{00}{8}{11}\CatSource{\src{k}{13}}} & \CatCell{5}{c}{\CatInt{-000}{505}\CatPM \CatErrInt{00}{2}\CatSource{\src{v}{13}}} & \CatCell{6}{c}{\CatDec{-0}{00}{-1}{68}} & \CatCell{7}{l}{ESO 489-056} & \CatCell{8}{c}{\CatDec{-0}{00}{-1}{57}} &  &  & \\
\CatCell{0}{l}{ESO 489-056} & \CatCell{1}{c}{\CatCoord{062617.0}{-261556}} & \CatCell{2}{c}{\CatDec{00}{00}{6}{18}\CatSource{\src{d}{14}}} & \CatCell{3}{l}{TRGB} & \CatCell{4}{c}{\CatKFlag\CatDec{0}{00}{7}{66}\CatSource{\src{k}{14}}} & \CatCell{5}{c}{\CatInt{-000}{492}\CatPM \CatErrInt{00}{1}\CatSource{\src{v}{14}}} & \CatCell{6}{c}{\CatDec{-0}{00}{-1}{23}} & \CatCell{7}{l}{ESO 490-017} &  & \CatCell{9}{c}{\CatDec{000}{0}{284}{6}} & \CatCell{10}{c}{\CatInt{-000}{-13}\CatPM \CatErrDec{00}{0}{2}{2}} & \CatCell{11}{c}{\CatDec{000}{00000}{5}{70}}\\
\addlinespace[2pt]
\CatCell{0}{l}{HIZSS 003} & \CatCell{1}{c}{\CatCoord{070029.3}{-041230}} & \CatCell{2}{c}{\CatDec{00}{00}{6}{64}\CatSource{\src{d}{15}}} & \CatCell{3}{l}{TRGB} & \CatCell{4}{c}{\CatKFlag\CatDec{0}{00}{8}{56}\CatSource{\src{k}{15}}} & \CatCell{5}{c}{\CatInt{-000}{288}\CatPM \CatErrInt{00}{3}\CatSource{\src{v}{15}}} & \CatCell{6}{c}{\CatDec{-0}{00}{4}{90}} & \CatCell{7}{l}{HIZSS 003B} & \CatCell{8}{c}{\CatDec{-0}{00}{-0}{69}} &  &  & \\
\CatCell{0}{l}{HIZSS 003B} & \CatCell{1}{c}{\CatCoord{070024.7}{-041318}} & \CatCell{2}{c}{\CatDec{00}{00}{6}{64}\CatSource{\src{d}{16}}} & \CatCell{3}{l}{mem} & \CatCell{4}{c}{\CatKFlag\CatDec{0}{00}{8}{16}\CatSource{\src{k}{16}}} & \CatCell{5}{c}{\CatInt{-000}{323}\CatPM \CatErrInt{00}{1}\CatSource{\src{v}{16}}} & \CatCell{6}{c}{\CatDec{-0}{00}{5}{30}} & \CatCell{7}{l}{HIZSS 003} &  & \CatCell{9}{c}{\CatDec{000}{0}{2}{7}} & \CatCell{10}{c}{\CatInt{-000}{+35}\CatPM \CatErrDec{00}{0}{3}{2}} & \CatCell{11}{c}{\CatDec{000}{00000}{0}{39}}\\
\addlinespace[2pt]
\CatCell{0}{l}{DDO 46} & \CatCell{1}{c}{\CatCoord{074125.8}{+400645}} & \CatCell{2}{c}{\CatDec{00}{00}{10}{14}\CatSource{\src{d}{17}}} & \CatCell{3}{l}{TRGB} & \CatCell{4}{c}{\CatDec{0}{00}{8}{45}\CatSource{\src{k}{17}}} & \CatCell{5}{c}{\CatInt{-000}{361}\CatPM \CatErrInt{00}{1}\CatSource{\src{v}{17}}} & \CatCell{6}{c}{\CatDec{-0}{00}{-1}{05}} & \CatCell{7}{l}{dw 0741+40} & \CatCell{8}{c}{\CatDec{-0}{00}{-0}{17}} &  &  & \\
\CatCell{0}{l}{DDO 43} & \CatCell{1}{c}{\CatCoord{072817.2}{+404613}} & \CatCell{2}{c}{\CatDec{00}{00}{10}{24}\CatSource{\src{d}{18}}} & \CatCell{3}{l}{TRGB} & \CatCell{4}{c}{\CatDec{0}{00}{8}{11}\CatSource{\src{k}{18}}} & \CatCell{5}{c}{\CatInt{-000}{353}\CatPM \CatErrInt{00}{2}\CatSource{\src{v}{18}}} & \CatCell{6}{c}{\CatDec{-0}{00}{-1}{54}} & \CatCell{7}{l}{DDO 46} &  & \CatCell{9}{c}{\CatDec{000}{0}{457}{6}} & \CatCell{10}{c}{\CatInt{-000}{-8}\CatPM \CatErrDec{00}{0}{2}{2}} & \CatCell{11}{c}{\CatDec{000}{00000}{3}{47}}\\
\CatCell{0}{l}{SMDG 0740+40} & \CatCell{1}{c}{\CatCoord{074023.0}{+403256}} & \CatCell{2}{c}{\CatDec{00}{00}{10}{30}\CatSource{\src{d}{19}}} & \CatCell{3}{l}{NAM} & \CatCell{4}{c}{\CatKFlag\CatDec{0}{00}{6}{67}\CatSource{\src{k}{19}}} & \CatCell{5}{c}{\CatInt{-000}{354}\CatPM \CatErrInt{00}{4}\CatSource{\src{v}{19}}} & \CatCell{6}{c}{\CatDec{-0}{00}{0}{32}} & \CatCell{7}{l}{DDO 46} &  & \CatCell{9}{c}{\CatDec{000}{0}{84}{9}} & \CatCell{10}{c}{\CatInt{-000}{-7}\CatPM \CatErrDec{00}{0}{4}{1}} & \CatCell{11}{c}{\CatDec{000}{00000}{0}{49}}\\
\CatCell{0}{l}{\textit{dw 0741+4005}} & \CatCell{1}{c}{\CatCoord{074134.2}{+400503}} & \CatCell{2}{c}{\CatDec{00}{00}{10}{28}\CatSource{\src{d}{20}}} & \CatCell{3}{l}{SBF} & \CatCell{4}{c}{\CatKFlag\CatDec{0}{00}{6}{85}\CatSource{\src{k}{20}}} & \CatCell{5}{c}{\CatInt{-000}{287}\CatPM \CatErrInt{00}{16}\CatSource{\src{v}{20}}} & \CatCell{6}{c}{\CatDec{-0}{00}{0}{57}} & \CatCell{7}{l}{DDO 46} &  & \CatCell{9}{c}{\CatDec{000}{0}{6}{9}} & \CatCell{10}{c}{\CatInt{-000}{-74}\CatPM \CatErrDec{00}{0}{16}{0}} & \CatCell{11}{c}{\CatDec{000}{00000}{4}{47}}\\
\addlinespace[2pt]
\CatCell{0}{l}{DDO 47} & \CatCell{1}{c}{\CatCoord{074155.0}{+164802}} & \CatCell{2}{c}{\CatDec{00}{00}{7}{99}\CatSource{\src{d}{21}}} & \CatCell{3}{l}{TRGB} & \CatCell{4}{c}{\CatDec{0}{00}{8}{72}\CatSource{\src{k}{21}}} & \CatCell{5}{c}{\CatInt{-000}{270}\CatPM \CatErrInt{00}{2}\CatSource{\src{v}{21}}} & \CatCell{6}{c}{\CatDec{-0}{00}{-0}{69}} & \CatCell{7}{l}{KK 65} & \CatCell{8}{c}{\CatDec{-0}{00}{-0}{76}} &  &  & \\
\CatCell{0}{l}{UGC 4115} & \CatCell{1}{c}{\CatCoord{075701.8}{+142327}} & \CatCell{2}{c}{\CatDec{00}{00}{7}{70}\CatSource{\src{d}{22}}} & \CatCell{3}{l}{TRGB} & \CatCell{4}{c}{\CatDec{0}{00}{8}{24}\CatSource{\src{k}{22}}} & \CatCell{5}{c}{\CatInt{-000}{343}\CatPM \CatErrInt{00}{2}\CatSource{\src{v}{22}}} & \CatCell{6}{c}{\CatDec{-0}{00}{-1}{72}} & \CatCell{7}{l}{DDO 47} &  & \CatCell{9}{c}{\CatDec{000}{0}{608}{6}} & \CatCell{10}{c}{\CatInt{-000}{+73}\CatPM \CatErrDec{00}{0}{2}{8}} & \CatCell{11}{c}{\CatDec{000}{00000}{384}{06}}\\
\CatCell{0}{l}{KK 65} & \CatCell{1}{c}{\CatCoord{074231.2}{+163340}} & \CatCell{2}{c}{\CatDec{00}{00}{7}{81}\CatSource{\src{d}{23}}} & \CatCell{3}{l}{TRGB} & \CatCell{4}{c}{\CatDec{0}{00}{8}{09}\CatSource{\src{k}{23}}} & \CatCell{5}{c}{\CatInt{-000}{281}\CatPM \CatErrInt{00}{2}\CatSource{\src{v}{23}}} & \CatCell{6}{c}{\CatDec{-0}{00}{-0}{06}} & \CatCell{7}{l}{DDO 47} &  & \CatCell{9}{c}{\CatDec{000}{0}{39}{0}} & \CatCell{10}{c}{\CatInt{-000}{+11}\CatPM \CatErrDec{00}{0}{2}{8}} & \CatCell{11}{c}{\CatDec{000}{00000}{0}{56}}\\
\addlinespace[2pt]
\CatCell{0}{l}{DDO 64} & \CatCell{1}{c}{\CatCoord{095022.4}{+312915}} & \CatCell{2}{c}{\CatDec{00}{00}{10}{91}\CatSource{\src{d}{24}}} & \CatCell{3}{l}{TF} & \CatCell{4}{c}{\CatDec{0}{00}{8}{41}\CatSource{\src{k}{24}}} & \CatCell{5}{c}{\CatInt{-000}{521}\CatPM \CatErrInt{00}{2}\CatSource{\src{v}{24}}} & \CatCell{6}{c}{\CatDec{-0}{00}{2}{96}} & \CatCell{7}{l}{KK 78} & \CatCell{8}{c}{\CatDec{-0}{00}{-0}{56}} &  &  & \\
\CatCell{0}{l}{KK 78} & \CatCell{1}{c}{\CatCoord{095019.6}{+312724}} & \CatCell{2}{c}{\CatDec{00}{00}{10}{91}\CatSource{\src{d}{25}}} & \CatCell{3}{l}{mem} & \CatCell{4}{c}{\CatKFlag\CatDec{0}{00}{7}{29}\CatSource{\src{k}{25}}} & \CatCell{5}{c}{\CatInt{-000}{539}\CatPM \CatErrInt{00}{4}\CatSource{\src{v}{25}}} & \CatCell{6}{c}{\CatDec{-0}{00}{4}{08}} & \CatCell{7}{l}{DDO 64} &  & \CatCell{9}{c}{\CatDec{000}{0}{6}{2}} & \CatCell{10}{c}{\CatInt{-000}{+18}\CatPM \CatErrDec{00}{0}{4}{5}} & \CatCell{11}{c}{\CatDec{000}{00000}{0}{24}}\\
\addlinespace[2pt]
\CatCell{0}{l}{DDO 68} & \CatCell{1}{c}{\CatCoord{095645.7}{+284930}} & \CatCell{2}{c}{\CatDec{00}{00}{12}{74}\CatSource{\src{d}{26}}} & \CatCell{3}{l}{TRGB} & \CatCell{4}{c}{\CatDec{0}{00}{8}{40}\CatSource{\src{k}{26}}} & \CatCell{5}{c}{\CatInt{-000}{503}\CatPM \CatErrInt{00}{8}\CatSource{\src{v}{26}}} & \CatCell{6}{c}{\CatDec{-0}{00}{0}{11}} & \CatCell{7}{l}{DDO 68-C} & \CatCell{8}{c}{\CatDec{-0}{00}{-0}{76}} &  &  & \\
\CatCell{0}{l}{DDO 68-C} & \CatCell{1}{c}{\CatCoord{095641.1}{+290051}} & \CatCell{2}{c}{\CatDec{00}{00}{12}{70}\CatSource{\src{d}{27}}} & \CatCell{3}{l}{TRGB} & \CatCell{4}{c}{\CatKFlag\CatDec{0}{00}{7}{37}\CatSource{\src{k}{27}}} & \CatCell{5}{c}{\CatInt{-000}{506}\CatPM \CatErrInt{00}{1}\CatSource{\src{v}{27}}} & \CatCell{6}{c}{\CatDec{-0}{00}{1}{14}} & \CatCell{7}{l}{DDO 68} &  & \CatCell{9}{c}{\CatDec{000}{0}{42}{2}} & \CatCell{10}{c}{\CatInt{-000}{+3}\CatPM \CatErrDec{00}{0}{8}{1}} & \CatCell{11}{c}{\CatDec{000}{00000}{0}{045}}\\
\addlinespace[2pt]
\CatCell{0}{l}{NGC 3109} & \CatCell{1}{c}{\CatCoord{100307.2}{-260936}} & \CatCell{2}{c}{\CatDec{00}{00}{1}{31}\CatSource{\src{d}{28}}} & \CatCell{3}{l}{TRGB} & \CatCell{4}{c}{\CatDec{0}{00}{8}{56}\CatSource{\src{k}{28}}} & \CatCell{5}{c}{\CatInt{-000}{403}\CatPM \CatErrInt{00}{2}\CatSource{\src{v}{28}}} & \CatCell{6}{c}{\CatDec{-0}{00}{-0}{33}} & \CatCell{7}{l}{Antlia} & \CatCell{8}{c}{\CatDec{-0}{00}{-1}{22}} &  &  & \\
\CatCell{0}{l}{Antlia} & \CatCell{1}{c}{\CatCoord{100404.0}{-271955}} & \CatCell{2}{c}{\CatDec{00}{00}{1}{34}\CatSource{\src{d}{29}}} & \CatCell{3}{l}{TRGB} & \CatCell{4}{c}{\CatDec{0}{00}{6}{48}\CatSource{\src{k}{29}}} & \CatCell{5}{c}{\CatInt{-000}{362}\CatPM \CatErrInt{00}{1}\CatSource{\src{v}{29}}} & \CatCell{6}{c}{\CatDec{-0}{00}{1}{75}} & \CatCell{7}{l}{NGC 3109} &  & \CatCell{9}{c}{\CatDec{000}{0}{27}{2}} & \CatCell{10}{c}{\CatInt{-000}{-41}\CatPM \CatErrDec{00}{0}{2}{2}} & \CatCell{11}{c}{\CatDec{000}{00000}{5}{42}}\\
\CatCell{0}{l}{Antlia B} & \CatCell{1}{c}{\CatCoord{094856.1}{-255924}} & \CatCell{2}{c}{\CatDec{00}{00}{1}{29}\CatSource{\src{d}{30}}} & \CatCell{3}{l}{TRGB} & \CatCell{4}{c}{\CatKFlag\CatDec{0}{00}{6}{09}\CatSource{\src{k}{30}}} & \CatCell{5}{c}{\CatInt{-000}{376}\CatPM \CatErrInt{00}{2}\CatSource{\src{v}{30}}} & \CatCell{6}{c}{\CatDec{-0}{00}{0}{84}} & \CatCell{7}{l}{NGC 3109} &  & \CatCell{9}{c}{\CatDec{000}{0}{72}{9}} & \CatCell{10}{c}{\CatInt{-000}{-27}\CatPM \CatErrDec{00}{0}{2}{8}} & \CatCell{11}{c}{\CatDec{000}{00000}{6}{30}}\\
\addlinespace[2pt]
\CatCell{0}{l}{UGC 06456} & \CatCell{1}{c}{\CatCoord{112800.6}{+785929}} & \CatCell{2}{c}{\CatDec{00}{00}{4}{43}\CatSource{\src{d}{31}}} & \CatCell{3}{l}{TRGB} & \CatCell{4}{c}{\CatDec{0}{00}{7}{62}\CatSource{\src{k}{31}}} & \CatCell{5}{c}{\CatInt{-000}{-94}\CatPM \CatErrInt{00}{2}\CatSource{\src{v}{31}}} & \CatCell{6}{c}{\CatDec{-0}{00}{-0}{19}} & \CatCell{7}{l}{UGC 6451} & \CatCell{8}{c}{\CatDec{-0}{00}{0}{41}} &  &  & \\
\CatCell{0}{l}{UGC 06451} & \CatCell{1}{c}{\CatCoord{112846.4}{+793607}} & \CatCell{2}{c}{\CatDec{00}{00}{4}{40}\CatSource{\src{d}{32}}} & \CatCell{3}{l}{TRGB} & \CatCell{4}{c}{\CatKFlag\CatDec{0}{00}{7}{45}\CatSource{\src{k}{32}}} & \CatCell{5}{c}{\CatInt{-000}{50}\CatPM \CatErrInt{00}{1}\CatSource{\src{v}{32}}} & \CatCell{6}{c}{\CatDec{-0}{00}{-0}{04}} & \CatCell{7}{l}{UGC 6456} &  & \CatCell{9}{c}{\CatDec{000}{0}{47}{3}} & \CatCell{10}{c}{\CatInt{-000}{+144}\CatPM \CatErrDec{00}{0}{2}{2}} & \CatCell{11}{c}{\CatDec{000}{00000}{116}{11}}\\
\CatBottomRule
\end{tabular}\par}

\end{table*}

\begingroup\capstartfalse
\begin{table*}[p]
\centering
\CatContinuation
\vspace{4pt}
{\CatSetup
\begin{tabular}{@{}cccc@{\hspace{4.5pt}}ccc@{\hspace{4.5pt}}ccccc@{}}
\CatTopRule
\CatCell{0}{l}{\CatHead{l}{Name}{}} & \CatCell{1}{c}{\CatHead{c}{RA/Dec}{(J2000)}} & \CatCell{2}{c}{\CatHead{c}{$D$}{(Mpc)}\hspace{\CatSrcWidth}} & \CatCell{3}{l}{\CatHead{l}{Method}{}} & \CatCell{4}{c}{\CatHead{c}{$\log L_K$}{}} & \CatCell{5}{c}{\CatHead{c}{$V_h$}{(km s$^{-1}$)}\hspace{\CatSrcWidth}} & \CatCell{6}{c}{\CatHead{c}{$\Theta_1$}{}} & \CatCell{7}{l}{\CatHead{l}{MD}{}} & \CatCell{8}{c}{\CatHead{c}{$\Theta_j$}{}} & \CatCell{9}{c}{\CatHead{c}{$R_p$}{(kpc)}} & \CatCell{10}{c}{\CatHead{c}{$\Delta V$}{(km s$^{-1}$)}} & \CatCell{11}{c}{\CatHead{c}{$M_p$}{($10^{10}M_\odot$)}}\\
\CatMidRule
\CatCell{0}{l}{MAPS 1206+31} & \CatCell{1}{c}{\CatCoord{120634.5}{+312033}} & \CatCell{2}{c}{\CatDec{00}{00}{6}{43}\CatSource{\src{d}{33}}} & \CatCell{3}{l}{NAM} & \CatCell{4}{c}{\CatKFlag\CatDec{0}{00}{7}{64}\CatSource{\src{k}{33}}} & \CatCell{5}{c}{\CatInt{-000}{568}\CatPM \CatErrInt{00}{27}\CatSource{\src{v}{33}}} & \CatCell{6}{c}{\CatDec{-0}{00}{0}{31}} & \CatCell{7}{l}{PGC 4310323} & \CatCell{8}{c}{\CatDec{-0}{00}{0}{09}} &  &  & \\
\CatCell{0}{l}{PGC 4310323} & \CatCell{1}{c}{\CatCoord{120531.0}{+310434}} & \CatCell{2}{c}{\CatDec{00}{00}{6}{43}\CatSource{\src{d}{34}}} & \CatCell{3}{l}{NAM} & \CatCell{4}{c}{\CatKFlag\CatDec{0}{00}{7}{05}\CatSource{\src{k}{34}}} & \CatCell{5}{c}{\CatInt{-000}{569}\CatPM \CatErrInt{00}{75}\CatSource{\src{v}{34}}} & \CatCell{6}{c}{\CatDec{-0}{00}{0}{89}} & \CatCell{7}{l}{MAPS 1206+31} &  & \CatCell{9}{c}{\CatDec{000}{0}{39}{2}} & \CatCell{10}{c}{\CatInt{-000}{+1}\CatPM \CatErrDec{00}{0}{79}{7}} & \CatCell{11}{c}{\CatDec{000}{00000}{0}{00464}}\\
\addlinespace[2pt]
\CatCell{0}{l}{NGC 4214} & \CatCell{1}{c}{\CatCoord{121538.9}{+361939}} & \CatCell{2}{c}{\CatDec{00}{00}{2}{81}\CatSource{\src{d}{35}}} & \CatCell{3}{l}{TRGB} & \CatCell{4}{c}{\CatDec{0}{00}{8}{96}\CatSource{\src{k}{35}}} & \CatCell{5}{c}{\CatInt{-000}{292}\CatPM \CatErrInt{00}{2}\CatSource{\src{v}{35}}} & \CatCell{6}{c}{\CatDec{-0}{00}{0}{65}} & \CatCell{7}{l}{NGC 4190} & \CatCell{8}{c}{\CatDec{-0}{00}{-0}{59}} &  &  & \\
\CatCell{0}{l}{NGC 4190} & \CatCell{1}{c}{\CatCoord{121344.6}{+363800}} & \CatCell{2}{c}{\CatDec{00}{00}{2}{77}\CatSource{\src{d}{36}}} & \CatCell{3}{l}{TRGB} & \CatCell{4}{c}{\CatDec{0}{00}{7}{88}\CatSource{\src{k}{36}}} & \CatCell{5}{c}{\CatInt{-000}{235}\CatPM \CatErrInt{00}{22}\CatSource{\src{v}{36}}} & \CatCell{6}{c}{\CatDec{-0}{00}{1}{72}} & \CatCell{7}{l}{NGC 4214} &  & \CatCell{9}{c}{\CatDec{000}{0}{24}{0}} & \CatCell{10}{c}{\CatInt{-000}{-57}\CatPM \CatErrDec{00}{0}{22}{1}} & \CatCell{11}{c}{\CatDec{000}{00000}{9}{25}}\\
\CatCell{0}{l}{DDO 99} & \CatCell{1}{c}{\CatCoord{115053.0}{+385250}} & \CatCell{2}{c}{\CatDec{00}{00}{2}{59}\CatSource{\src{d}{37}}} & \CatCell{3}{l}{TRGB} & \CatCell{4}{c}{\CatDec{0}{00}{7}{40}\CatSource{\src{k}{37}}} & \CatCell{5}{c}{\CatInt{-000}{251}\CatPM \CatErrInt{00}{2}\CatSource{\src{v}{37}}} & \CatCell{6}{c}{\CatDec{-0}{00}{-0}{62}} & \CatCell{7}{l}{NGC 4214} &  & \CatCell{9}{c}{\CatDec{000}{0}{271}{1}} & \CatCell{10}{c}{\CatInt{-000}{-41}\CatPM \CatErrDec{00}{0}{2}{8}} & \CatCell{11}{c}{\CatDec{000}{00000}{53}{97}}\\
\CatCell{0}{l}{DDO 147} & \CatCell{1}{c}{\CatCoord{124659.8}{+362835}} & \CatCell{2}{c}{\CatDec{00}{00}{2}{93}\CatSource{\src{d}{38}}} & \CatCell{3}{l}{TRGB} & \CatCell{4}{c}{\CatKFlag\CatDec{0}{00}{7}{17}\CatSource{\src{k}{38}}} & \CatCell{5}{c}{\CatInt{-000}{331}\CatPM \CatErrInt{00}{1}\CatSource{\src{v}{38}}} & \CatCell{6}{c}{\CatDec{-0}{00}{-0}{60}} & \CatCell{7}{l}{NGC 4214} &  & \CatCell{9}{c}{\CatDec{000}{0}{309}{4}} & \CatCell{10}{c}{\CatInt{-000}{+39}\CatPM \CatErrDec{00}{0}{2}{2}} & \CatCell{11}{c}{\CatDec{000}{00000}{55}{72}}\\
\CatCell{0}{l}{PGC 5059199} & \CatCell{1}{c}{\CatCoord{122409.9}{+261352}} & \CatCell{2}{c}{\CatDec{00}{00}{2}{70}\CatSource{\src{d}{39}}} & \CatCell{3}{l}{NAM} & \CatCell{4}{c}{\CatKFlag\CatDec{0}{00}{5}{25}\CatSource{\src{k}{39}}} & \CatCell{5}{c}{\CatInt{-000}{288}\CatPM \CatErrInt{00}{4}\CatSource{\src{v}{39}}} & \CatCell{6}{c}{\CatDec{-0}{00}{-1}{16}} & \CatCell{7}{l}{NGC 4214} &  & \CatCell{9}{c}{\CatDec{000}{0}{503}{1}} & \CatCell{10}{c}{\CatInt{-000}{-4}\CatPM \CatErrDec{00}{0}{4}{5}} & \CatCell{11}{c}{\CatDec{000}{00000}{0}{95}}\\
\addlinespace[2pt]
\CatCell{0}{l}{PGC 40195} & \CatCell{1}{c}{\CatCoord{122309.7}{+292059}} & \CatCell{2}{c}{\CatDec{00}{00}{6}{00}\CatSource{\src{d}{40}}} & \CatCell{3}{l}{NAM} & \CatCell{4}{c}{\CatDec{0}{00}{7}{74}\CatSource{\src{k}{40}}} & \CatCell{5}{c}{\CatInt{-000}{552}\CatPM \CatErrInt{00}{4}\CatSource{\src{v}{40}}} & \CatCell{6}{c}{\CatDec{-0}{00}{-0}{78}} & \CatCell{7}{l}{KK 144} & \CatCell{8}{c}{\CatDec{-0}{00}{0}{18}} &  &  & \\
\CatCell{0}{l}{KK 144} & \CatCell{1}{c}{\CatCoord{122527.9}{+282857}} & \CatCell{2}{c}{\CatDec{00}{00}{6}{00}\CatSource{\src{d}{41}}} & \CatCell{3}{l}{TRGB} & \CatCell{4}{c}{\CatKFlag\CatDec{0}{00}{7}{24}\CatSource{\src{k}{41}}} & \CatCell{5}{c}{\CatInt{-000}{480}\CatPM \CatErrInt{00}{2}\CatSource{\src{v}{41}}} & \CatCell{6}{c}{\CatDec{-0}{00}{-0}{28}} & \CatCell{7}{l}{PGC 40195} &  & \CatCell{9}{c}{\CatDec{000}{0}{105}{0}} & \CatCell{10}{c}{\CatInt{-000}{-72}\CatPM \CatErrDec{00}{0}{4}{5}} & \CatCell{11}{c}{\CatDec{000}{00000}{64}{48}}\\
\addlinespace[2pt]
\CatCell{0}{l}{NGC 4455} & \CatCell{1}{c}{\CatCoord{122844.1}{+224921}} & \CatCell{2}{c}{\CatDec{00}{00}{6}{61}\CatSource{\src{d}{42}}} & \CatCell{3}{l}{TRGB} & \CatCell{4}{c}{\CatDec{0}{00}{8}{74}\CatSource{\src{k}{42}}} & \CatCell{5}{c}{\CatInt{-000}{643}\CatPM \CatErrInt{00}{3}\CatSource{\src{v}{42}}} & \CatCell{6}{c}{\CatDec{-0}{00}{-0}{94}} & \CatCell{7}{l}{NGC 4631} & \CatCell{8}{c}{\CatDec{-0}{00}{0}{07}} &  &  & \\
\CatCell{0}{l}{KKH 80} & \CatCell{1}{c}{\CatCoord{122805.4}{+221727}} & \CatCell{2}{c}{\CatDec{00}{00}{6}{18}\CatSource{\src{d}{43}}} & \CatCell{3}{l}{TRGB} & \CatCell{4}{c}{\CatKFlag\CatDec{0}{00}{7}{23}\CatSource{\src{k}{43}}} & \CatCell{5}{c}{\CatInt{-000}{602}\CatPM \CatErrInt{00}{1}\CatSource{\src{v}{43}}} & \CatCell{6}{c}{\CatDec{-0}{00}{-0}{24}} & \CatCell{7}{l}{NGC 4455} &  & \CatCell{9}{c}{\CatDec{000}{0}{63}{7}} & \CatCell{10}{c}{\CatInt{-000}{-41}\CatPM \CatErrDec{00}{0}{3}{2}} & \CatCell{11}{c}{\CatDec{000}{00000}{12}{68}}\\
\addlinespace[2pt]
\CatCell{0}{l}{NGC 4688} & \CatCell{1}{c}{\CatCoord{124746.5}{+042010}} & \CatCell{2}{c}{\CatDec{00}{00}{6}{70}\CatSource{\src{d}{44}}} & \CatCell{3}{l}{TF} & \CatCell{4}{c}{\CatDec{0}{00}{8}{50}\CatSource{\src{k}{44}}} & \CatCell{5}{c}{\CatInt{-000}{984}\CatPM \CatErrInt{00}{1}\CatSource{\src{v}{44}}} & \CatCell{6}{c}{\CatDec{-0}{00}{2}{12}} & \CatCell{7}{l}{KK 164} & \CatCell{8}{c}{\CatDec{-0}{00}{0}{12}} &  &  & \\
\CatCell{0}{l}{KK 164} & \CatCell{1}{c}{\CatCoord{124759.6}{+042600}} & \CatCell{2}{c}{\CatDec{00}{00}{6}{71}\CatSource{\src{d}{45}}} & \CatCell{3}{l}{TF} & \CatCell{4}{c}{\CatKFlag\CatDec{0}{00}{7}{85}\CatSource{\src{k}{45}}} & \CatCell{5}{c}{\CatInt{-000}{1038}\CatPM \CatErrInt{00}{1}\CatSource{\src{v}{45}}} & \CatCell{6}{c}{\CatDec{-0}{00}{2}{78}} & \CatCell{7}{l}{NGC 4688} &  & \CatCell{9}{c}{\CatDec{000}{0}{13}{0}} & \CatCell{10}{c}{\CatInt{-000}{+54}\CatPM \CatErrDec{00}{0}{1}{4}} & \CatCell{11}{c}{\CatDec{000}{00000}{4}{50}}\\
\addlinespace[2pt]
\CatCell{0}{l}{DDO 161} & \CatCell{1}{c}{\CatCoord{130316.8}{-172523}} & \CatCell{2}{c}{\CatDec{00}{00}{6}{03}\CatSource{\src{d}{46}}} & \CatCell{3}{l}{TRGB} & \CatCell{4}{c}{\CatKFlag\CatDec{0}{00}{8}{74}\CatSource{\src{k}{46}}} & \CatCell{5}{c}{\CatInt{-000}{743}\CatPM \CatErrInt{00}{2}\CatSource{\src{v}{46}}} & \CatCell{6}{c}{\CatDec{-0}{00}{-0}{86}} & \CatCell{7}{l}{NGC 5236} & \CatCell{8}{c}{\CatDec{-0}{00}{-0}{97}} &  &  & \\
\CatCell{0}{l}{UGCA 319} & \CatCell{1}{c}{\CatCoord{130214.4}{-171415}} & \CatCell{2}{c}{\CatDec{00}{00}{5}{75}\CatSource{\src{d}{47}}} & \CatCell{3}{l}{TRGB} & \CatCell{4}{c}{\CatDec{0}{00}{8}{02}\CatSource{\src{k}{47}}} & \CatCell{5}{c}{\CatInt{-000}{755}\CatPM \CatErrInt{00}{4}\CatSource{\src{v}{47}}} & \CatCell{6}{c}{\CatDec{-0}{00}{-0}{53}} & \CatCell{7}{l}{DDO 161} &  & \CatCell{9}{c}{\CatDec{000}{0}{32}{6}} & \CatCell{10}{c}{\CatInt{-000}{+12}\CatPM \CatErrDec{00}{0}{4}{5}} & \CatCell{11}{c}{\CatDec{000}{00000}{0}{56}}\\
\CatCell{0}{l}{PGC 886203} & \CatCell{1}{c}{\CatCoord{130503.8}{-171525}} & \CatCell{2}{c}{\CatDec{00}{00}{6}{21}\CatSource{\src{d}{48}}} & \CatCell{3}{l}{SBF} & \CatCell{4}{c}{\CatKFlag\CatDec{0}{00}{7}{24}\CatSource{\src{k}{48}}} & \CatCell{5}{c}{\CatInt{-000}{725}\CatPM \CatErrInt{00}{4}\CatSource{\src{v}{48}}} & \CatCell{6}{c}{\CatDec{-0}{00}{-0}{06}} & \CatCell{7}{l}{DDO 161} &  & \CatCell{9}{c}{\CatDec{000}{0}{48}{1}} & \CatCell{10}{c}{\CatInt{-000}{-18}\CatPM \CatErrDec{00}{0}{4}{5}} & \CatCell{11}{c}{\CatDec{000}{00000}{1}{84}}\\
\addlinespace[2pt]
\CatCell{0}{l}{NGC 5023} & \CatCell{1}{c}{\CatCoord{131211.9}{+440219}} & \CatCell{2}{c}{\CatDec{00}{00}{5}{91}\CatSource{\src{d}{49}}} & \CatCell{3}{l}{TRGB} & \CatCell{4}{c}{\CatDec{0}{00}{8}{99}\CatSource{\src{k}{49}}} & \CatCell{5}{c}{\CatInt{-000}{407}\CatPM \CatErrInt{00}{4}\CatSource{\src{v}{49}}} & \CatCell{6}{c}{\CatDec{-0}{00}{-0}{89}} & \CatCell{7}{l}{M 101} & \CatCell{8}{c}{\CatDec{-0}{00}{-1}{12}} &  &  & \\
\CatCell{0}{l}{dw 1313+46} & \CatCell{1}{c}{\CatCoord{131302.0}{+463608}} & \CatCell{2}{c}{\CatDec{00}{00}{6}{22}\CatSource{\src{d}{50}}} & \CatCell{3}{l}{NAM} & \CatCell{4}{c}{\CatKFlag\CatDec{0}{00}{6}{67}\CatSource{\src{k}{50}}} & \CatCell{5}{c}{\CatInt{-000}{389}\CatPM \CatErrInt{00}{1}\CatSource{\src{v}{50}}} & \CatCell{6}{c}{\CatDec{-0}{00}{-0}{48}} & \CatCell{7}{l}{NGC 5023} &  & \CatCell{9}{c}{\CatDec{000}{0}{264}{9}} & \CatCell{10}{c}{\CatInt{-000}{-18}\CatPM \CatErrDec{00}{0}{4}{1}} & \CatCell{11}{c}{\CatDec{000}{00000}{10}{16}}\\
\addlinespace[2pt]
\CatCell{0}{l}{DDO 168} & \CatCell{1}{c}{\CatCoord{131428.6}{+455510}} & \CatCell{2}{c}{\CatDec{00}{00}{4}{16}\CatSource{\src{d}{51}}} & \CatCell{3}{l}{TRGB} & \CatCell{4}{c}{\CatDec{0}{00}{8}{11}\CatSource{\src{k}{51}}} & \CatCell{5}{c}{\CatInt{-000}{191}\CatPM \CatErrInt{00}{8}\CatSource{\src{v}{51}}} & \CatCell{6}{c}{\CatDec{-0}{00}{0}{68}} & \CatCell{7}{l}{DDO 167} & \CatCell{8}{c}{\CatDec{-0}{00}{1}{41}} &  &  & \\
\CatCell{0}{l}{DDO 167} & \CatCell{1}{c}{\CatCoord{131322.8}{+461911}} & \CatCell{2}{c}{\CatDec{00}{00}{4}{14}\CatSource{\src{d}{52}}} & \CatCell{3}{l}{TRGB} & \CatCell{4}{c}{\CatDec{0}{00}{7}{17}\CatSource{\src{k}{52}}} & \CatCell{5}{c}{\CatInt{-000}{150}\CatPM \CatErrInt{00}{2}\CatSource{\src{v}{52}}} & \CatCell{6}{c}{\CatDec{-0}{00}{1}{61}} & \CatCell{7}{l}{DDO 168} &  & \CatCell{9}{c}{\CatDec{000}{0}{32}{2}} & \CatCell{10}{c}{\CatInt{-000}{-41}\CatPM \CatErrDec{00}{0}{8}{2}} & \CatCell{11}{c}{\CatDec{000}{00000}{6}{40}}\\
\addlinespace[2pt]
\CatCell{0}{l}{ESO 383-091} & \CatCell{1}{c}{\CatCoord{135031.8}{-371720}} & \CatCell{2}{c}{\CatDec{00}{00}{11}{60}\CatSource{\src{d}{53}}} & \CatCell{3}{l}{TF} & \CatCell{4}{c}{\CatDec{0}{00}{8}{13}\CatSource{\src{k}{53}}} & \CatCell{5}{c}{\CatInt{-000}{1078}\CatPM \CatErrInt{00}{4}\CatSource{\src{v}{53}}} & \CatCell{6}{c}{\CatDec{-0}{00}{1}{19}} & \CatCell{7}{l}{PGC 623912} & \CatCell{8}{c}{\CatDec{-0}{00}{-1}{47}} &  &  & \\
\CatCell{0}{l}{PGC 623912} & \CatCell{1}{c}{\CatCoord{135113.9}{-372327}} & \CatCell{2}{c}{\CatDec{00}{00}{11}{60}\CatSource{\src{d}{54}}} & \CatCell{3}{l}{mem} & \CatCell{4}{c}{\CatKFlag\CatDec{0}{00}{7}{79}\CatSource{\src{k}{54}}} & \CatCell{5}{c}{\CatInt{-000}{1019}\CatPM \CatErrInt{00}{45}\CatSource{\src{v}{54}}} & \CatCell{6}{c}{\CatDec{-0}{00}{1}{53}} & \CatCell{7}{l}{ESO 383-091} &  & \CatCell{9}{c}{\CatDec{000}{0}{35}{0}} & \CatCell{10}{c}{\CatInt{-000}{-59}\CatPM \CatErrDec{00}{0}{45}{2}} & \CatCell{11}{c}{\CatDec{000}{00000}{14}{42}}\\
\addlinespace[2pt]
\CatCell{0}{l}{HIPASS 1558-10} & \CatCell{1}{c}{\CatCoord{155819.2}{-103206}} & \CatCell{2}{c}{\CatDec{00}{00}{11}{97}\CatSource{\src{d}{55}}} & \CatCell{3}{l}{NAM} & \CatCell{4}{c}{\CatKFlag\CatDec{0}{00}{8}{57}\CatSource{\src{k}{55}}} & \CatCell{5}{c}{\CatInt{-000}{935}\CatPM \CatErrInt{00}{6}\CatSource{\src{v}{55}}} & \CatCell{6}{c}{\CatDec{-0}{00}{-1}{72}} & \CatCell{7}{l}{Dw 1552-1027} & \CatCell{8}{c}{\CatDec{-0}{00}{-1}{30}} &  &  & \\
\CatCell{0}{l}{Dw 1552-1027} & \CatCell{1}{c}{\CatCoord{155219.2}{-102714}} & \CatCell{2}{c}{\CatDec{00}{00}{11}{76}\CatSource{\src{d}{56}}} & \CatCell{3}{l}{NAM} & \CatCell{4}{c}{\CatKFlag\CatDec{0}{00}{7}{95}\CatSource{\src{k}{56}}} & \CatCell{5}{c}{\CatInt{-000}{937}\CatPM \CatErrInt{00}{10}\CatSource{\src{v}{56}}} & \CatCell{6}{c}{\CatDec{-0}{00}{-1}{09}} & \CatCell{7}{l}{HIPASS 1558} &  & \CatCell{9}{c}{\CatDec{000}{0}{308}{6}} & \CatCell{10}{c}{\CatInt{-000}{+2}\CatPM \CatErrDec{00}{0}{11}{7}} & \CatCell{11}{c}{\CatDec{000}{00000}{0}{15}}\\
\CatBottomRule
\end{tabular}\par}
\vspace{5pt}
\begin{minipage}{\textwidth}
\footnotesize
\noindent Notes. Superscripts identify the original sources of $D$, photometry for $L_K$ and $V_h$, including those of recalibrated EDD distances. An asterisk preceding a luminosity marks a $K$ magnitude estimated from optical photometry. Luminosities are in solar units. Coordinates, MD and tidal indices retain the recorded LVGDB values. Distances and derived quantities use the adopted scale (Section~\ref{sec:lv_galaxies}). The catalogue density index $\Theta_j$ is the logarithm of the local $K$-band luminosity density within 1 Mpc relative to the cosmic mean \pasacitep{Karachentsev2013,Driver2012}. The projected separation is $R_p=D_{\rm host}\phi$, with angular separation $\phi$ in radians. $\Delta V$ is the companion velocity minus the primary velocity, and $M_p$ is defined in Equation~\eqref{eq:projectedmass} (\citealt{BahcallTremaine1981}). Distance methods are defined in Section~\ref{sec:sample}.\par
\smallskip\noindent\textit{References.} \textbf{1} \citet{src1996AAS119499S}.\allowbreak\enspace \textbf{2} \citet{RC3}.\allowbreak\enspace \textbf{3} \citet{src2003AA401483H}.\allowbreak\enspace \textbf{4} \citet{KarachentsevChazov2025}.\allowbreak\enspace \textbf{5} \citet{Karachentsev2013}.\allowbreak\enspace \hypertarget{sourcebib:EDD_legacy}{}\textbf{6} EDD (legacy calibration, LVGDB source code 2016; \href{https://edd.ifa.hawaii.edu/}{catalogue}).\allowbreak\enspace \textbf{7} \citet{Huchra2012}.\allowbreak\enspace \textbf{8} \citet{src2011AJ142170H}.\allowbreak\enspace \textbf{9} \citet{src2000AAS141469H}.\allowbreak\enspace \textbf{10} \citet{src2010ApJ716792F}.\allowbreak\enspace \textbf{11} \citet{Lauberts1989}.\allowbreak\enspace \textbf{12} \citet{src2004AJ12816K}.\allowbreak\enspace \textbf{13} \citet{Skrutskie2006}.\allowbreak\enspace \textbf{14} \citet{Kamphuis2015}.\allowbreak\enspace \textbf{15} \citet{Pustilnik2024}.\allowbreak\enspace \textbf{16} \citet{Anand2021}.\allowbreak\enspace \textbf{17} LVG team (2012, catalogue code \texttt{2012LVG.Magnitude.K}).\allowbreak\enspace \textbf{18} \citet{src2005ApJS160149S}.\allowbreak\enspace \textbf{19} \citet{src2012MNRAS4202924K}.\allowbreak\enspace \textbf{20} \citet{src2006AJ1312056W}.\allowbreak\enspace \textbf{21} \citet{src2008MNRAS3861667B}.\allowbreak\enspace \textbf{22} \citet{src2002AA38829P}.\allowbreak\enspace \textbf{23} \citet{src2019ApJ88052A}.\allowbreak\enspace \textbf{24} \citet{src2004AJ1272031K}.\allowbreak\enspace \textbf{25} \citet{src2005MNRAS359L53B}.\allowbreak\enspace \textbf{26} \citet{Chazov2026}.\allowbreak\enspace \textbf{27} \citet{src2008AA487147V}.\allowbreak\enspace \textbf{28} \citet{src2025AJ17023N}.\allowbreak\enspace \textbf{29} \citet{Li2026a}.\allowbreak\enspace \textbf{30} \citet{src1996ApJS105269H}.\allowbreak\enspace \textbf{31} \citet{src2005AJ1301593V}.\allowbreak\enspace \textbf{32} \citet{src2002AA38472M}.\allowbreak\enspace \textbf{33} \citet{src2003AA405951M}.\allowbreak\enspace \textbf{34} \citet{Cannon2014}.\allowbreak\enspace \textbf{35} \citet{Lewis1985}.\allowbreak\enspace \textbf{36} \citet{Correnti2025}.\allowbreak\enspace \textbf{37} \citet{Sand2015}.\allowbreak\enspace \textbf{38} L.~Makarova et al. (in preparation, HST/TRGB distances).\allowbreak\enspace \textbf{39} \citet{src2019Ap629S}.\allowbreak\enspace \textbf{40} \citet{src2004ApJ607202M}.\allowbreak\enspace \textbf{41} \citet{SDSSDR6}.\allowbreak\enspace \textbf{42} \citet{src1985AA143216H}.\allowbreak\enspace \textbf{43} \citet{src1986AAS63323H}.\allowbreak\enspace \textbf{44} \citet{src1998AAS128459M}.\allowbreak\enspace \textbf{45} \citet{Haynes2018}.\allowbreak\enspace \textbf{46} \citet{src2015ApJS21912A}.\allowbreak\enspace \textbf{47} \citet{src2018ApJ85862K}.\allowbreak\enspace \textbf{48} \citet{src2025ApJ98958H}.\allowbreak\enspace \textbf{49} \citet{src2005MNRAS36134D}.\allowbreak\enspace \textbf{50} \citet{LiDDO1612026}.\allowbreak\enspace \textbf{51} \citet{src2000AAS14619P}.\allowbreak\enspace \textbf{52} \citet{src2024MNRAS533925M}.\allowbreak\enspace \textbf{53} \citet{Karachentsev2024FAST}.\allowbreak\enspace \textbf{54} \citet{src2002AA38929S}.\allowbreak\enspace \textbf{55} \citet{src2008ApJ676184T}.\allowbreak\enspace \textbf{56} \citet{src2005PASA22277J}.\allowbreak\enspace \textbf{57} \citet{src2009MNRAS399683J}.\par
\end{minipage}
\end{table*}
\endgroup

\begin{table*}[!t]
\centering
\caption{Dwarf-galaxy systems in larger Local Volume groups.}\label{tab:subgroups}
\vspace{4pt}
{\CatSetup
\begin{tabular}{@{}cccc@{\hspace{4.5pt}}ccc@{\hspace{4.5pt}}ccccc@{}}
\CatTopRule
\CatCell{0}{l}{\CatHead{l}{Name}{}} & \CatCell{1}{c}{\CatHead{c}{RA/Dec}{(J2000)}} & \CatCell{2}{c}{\CatHead{c}{$D$}{(Mpc)}\hspace{\CatSrcWidth}} & \CatCell{3}{l}{\CatHead{l}{Method}{}} & \CatCell{4}{c}{\CatHead{c}{$\log L_K$}{}} & \CatCell{5}{c}{\CatHead{c}{$V_h$}{(km s$^{-1}$)}\hspace{\CatSrcWidth}} & \CatCell{6}{c}{\CatHead{c}{$\Theta_1$}{}} & \CatCell{7}{l}{\CatHead{l}{MD}{}} & \CatCell{8}{c}{\CatHead{c}{$\Theta_j$}{}} & \CatCell{9}{c}{\CatHead{c}{$R_p$}{(kpc)}} & \CatCell{10}{c}{\CatHead{c}{$\Delta V$}{(km s$^{-1}$)}} & \CatCell{11}{c}{\CatHead{c}{$M_p$}{($10^{10}M_\odot$)}}\\
\CatMidRule
\CatCell{0}{l}{NGC 185} & \CatCell{1}{c}{\CatCoord{003858.0}{+482010}} & \CatCell{2}{c}{\CatDec{00}{00}{0}{64}\CatSource{\src{d}{57}}} & \CatCell{3}{l}{TRGB} & \CatCell{4}{c}{\CatDec{0}{00}{8}{33}\CatSource{\src{k}{57}}} & \CatCell{5}{c}{\CatInt{-000}{-203}\CatPM \CatErrInt{00}{1}\CatSource{\src{v}{57}}} & \CatCell{6}{c}{\CatDec{-0}{00}{2}{33}} & \CatCell{7}{l}{M 31} & \CatCell{8}{c}{\CatDec{-0}{00}{1}{75}} &  &  & \\
\CatCell{0}{l}{NGC 147} & \CatCell{1}{c}{\CatCoord{003311.6}{+483028}} & \CatCell{2}{c}{\CatDec{00}{00}{0}{73}\CatSource{\src{d}{58}}} & \CatCell{3}{l}{TRGB} & \CatCell{4}{c}{\CatDec{0}{00}{8}{18}\CatSource{\src{k}{58}}} & \CatCell{5}{c}{\CatInt{-000}{-193}\CatPM \CatErrInt{00}{3}\CatSource{\src{v}{58}}} & \CatCell{6}{c}{\CatDec{-0}{00}{2}{76}} & \CatCell{7}{l}{M 31} &  & \CatCell{9}{c}{\CatDec{000}{0}{10}{9}} & \CatCell{10}{c}{\CatInt{-000}{+10}\CatPM \CatErrDec{00}{0}{3}{2}} & \CatCell{11}{c}{\CatDec{000}{00000}{0}{13}}\\
\addlinespace[2pt]
\CatCell{0}{l}{Dw 2} & \CatCell{1}{c}{\CatCoord{025408.5}{+590019}} & \CatCell{2}{c}{\CatDec{00}{00}{6}{00}\CatSource{\src{d}{59}}} & \CatCell{3}{l}{NAM} & \CatCell{4}{c}{\CatDec{0}{00}{8}{96}\CatSource{\src{k}{59}}} & \CatCell{5}{c}{\CatInt{-000}{94}\CatPM \CatErrInt{00}{2}\CatSource{\src{v}{59}}} & \CatCell{6}{c}{\CatDec{-0}{00}{1}{73}} & \CatCell{7}{l}{Maffei 2} & \CatCell{8}{c}{\CatDec{-0}{00}{2}{17}} &  &  & \\
\CatCell{0}{l}{MB 3} & \CatCell{1}{c}{\CatCoord{025543.6}{+585142}} & \CatCell{2}{c}{\CatDec{00}{00}{5}{47}\CatSource{\src{d}{60}}} & \CatCell{3}{l}{NAM} & \CatCell{4}{c}{\CatDec{0}{00}{8}{61}\CatSource{\src{k}{60}}} & \CatCell{5}{c}{\CatInt{-000}{59}\CatPM \CatErrInt{00}{1}\CatSource{\src{v}{60}}} & \CatCell{6}{c}{\CatDec{-0}{00}{1}{73}} & \CatCell{7}{l}{Maffei 2} &  & \CatCell{9}{c}{\CatDec{000}{0}{26}{2}} & \CatCell{10}{c}{\CatInt{-000}{-35}\CatPM \CatErrDec{00}{0}{2}{2}} & \CatCell{11}{c}{\CatDec{000}{00000}{3}{80}}\\
\addlinespace[2pt]
\CatCell{0}{l}{CGCG 262-028} & \CatCell{1}{c}{\CatCoord{074732.1}{+511129}} & \CatCell{2}{c}{\CatDec{00}{00}{9}{80}\CatSource{\src{d}{61}}} & \CatCell{3}{l}{TF} & \CatCell{4}{c}{\CatDec{0}{00}{8}{18}\CatSource{\src{k}{61}}} & \CatCell{5}{c}{\CatInt{-000}{433}\CatPM \CatErrInt{00}{3}\CatSource{\src{v}{61}}} & \CatCell{6}{c}{\CatDec{-0}{00}{-1}{33}} & \CatCell{7}{l}{NGC 2841} & \CatCell{8}{c}{\CatDec{-0}{00}{-1}{60}} &  &  & \\
\CatCell{0}{l}{KKH 40} & \CatCell{1}{c}{\CatCoord{074656.4}{+511746}} & \CatCell{2}{c}{\CatDec{00}{00}{9}{03}\CatSource{\src{d}{62}}} & \CatCell{3}{l}{TRGB} & \CatCell{4}{c}{\CatKFlag\CatDec{0}{00}{7}{63}\CatSource{\src{k}{62}}} & \CatCell{5}{c}{\CatInt{-000}{445}\CatPM \CatErrInt{00}{8}\CatSource{\src{v}{62}}} & \CatCell{6}{c}{\CatDec{-0}{00}{-1}{28}} & \CatCell{7}{l}{NGC 2841} &  & \CatCell{9}{c}{\CatDec{000}{0}{24}{0}} & \CatCell{10}{c}{\CatInt{-000}{+12}\CatPM \CatErrDec{00}{0}{8}{5}} & \CatCell{11}{c}{\CatDec{000}{00000}{0}{41}}\\
\addlinespace[2pt]
\CatCell{0}{l}{DDO 126} & \CatCell{1}{c}{\CatCoord{122705.1}{+370833}} & \CatCell{2}{c}{\CatDec{00}{00}{4}{87}\CatSource{\src{d}{63}}} & \CatCell{3}{l}{TRGB} & \CatCell{4}{c}{\CatDec{0}{00}{8}{07}\CatSource{\src{k}{63}}} & \CatCell{5}{c}{\CatInt{-000}{217}\CatPM \CatErrInt{00}{3}\CatSource{\src{v}{63}}} & \CatCell{6}{c}{\CatDec{-0}{00}{-0}{02}} & \CatCell{7}{l}{NGC 4736} & \CatCell{8}{c}{\CatDec{-0}{00}{1}{43}} &  &  & \\
\CatCell{0}{l}{DDO 127} & \CatCell{1}{c}{\CatCoord{122828.5}{+371400}} & \CatCell{2}{c}{\CatDec{00}{00}{4}{60}\CatSource{\src{d}{64}}} & \CatCell{3}{l}{TRGB} & \CatCell{4}{c}{\CatKFlag\CatDec{0}{00}{7}{62}\CatSource{\src{k}{64}}} & \CatCell{5}{c}{\CatInt{-000}{292}\CatPM \CatErrInt{00}{9}\CatSource{\src{v}{64}}} & \CatCell{6}{c}{\CatDec{-0}{00}{0}{36}} & \CatCell{7}{l}{NGC 4736} &  & \CatCell{9}{c}{\CatDec{000}{0}{24}{8}} & \CatCell{10}{c}{\CatInt{-000}{+75}\CatPM \CatErrDec{00}{0}{9}{5}} & \CatCell{11}{c}{\CatDec{000}{00000}{16}{50}}\\
\addlinespace[2pt]
\CatCell{0}{l}{NGC 4707} & \CatCell{1}{c}{\CatCoord{124822.9}{+510953}} & \CatCell{2}{c}{\CatDec{00}{00}{6}{38}\CatSource{\src{d}{65}}} & \CatCell{3}{l}{TRGB} & \CatCell{4}{c}{\CatDec{0}{00}{8}{23}\CatSource{\src{k}{65}}} & \CatCell{5}{c}{\CatInt{-000}{468}\CatPM \CatErrInt{00}{1}\CatSource{\src{v}{65}}} & \CatCell{6}{c}{\CatDec{-0}{00}{-0}{45}} & \CatCell{7}{l}{NGC 4258} & \CatCell{8}{c}{\CatDec{-0}{00}{0}{10}} &  &  & \\
\CatCell{0}{l}{UGC 7950} & \CatCell{1}{c}{\CatCoord{124656.4}{+513647}} & \CatCell{2}{c}{\CatDec{00}{00}{7}{04}\CatSource{\src{d}{66}}} & \CatCell{3}{l}{SBF} & \CatCell{4}{c}{\CatDec{0}{00}{8}{16}\CatSource{\src{k}{66}}} & \CatCell{5}{c}{\CatInt{-000}{493}\CatPM \CatErrInt{00}{20}\CatSource{\src{v}{66}}} & \CatCell{6}{c}{\CatDec{-0}{00}{-0}{06}} & \CatCell{7}{l}{NGC 4258} &  & \CatCell{9}{c}{\CatDec{000}{0}{55}{9}} & \CatCell{10}{c}{\CatInt{-000}{+25}\CatPM \CatErrDec{00}{0}{20}{0}} & \CatCell{11}{c}{\CatDec{000}{00000}{4}{13}}\\
\addlinespace[2pt]
\CatCell{0}{l}{DDO 169} & \CatCell{1}{c}{\CatCoord{131530.7}{+472947}} & \CatCell{2}{c}{\CatDec{00}{00}{4}{31}\CatSource{\src{d}{67}}} & \CatCell{3}{l}{TRGB} & \CatCell{4}{c}{\CatDec{0}{00}{7}{71}\CatSource{\src{k}{67}}} & \CatCell{5}{c}{\CatInt{-000}{262}\CatPM \CatErrInt{00}{5}\CatSource{\src{v}{67}}} & \CatCell{6}{c}{\CatDec{-0}{00}{0}{28}} & \CatCell{7}{l}{NGC 4736} & \CatCell{8}{c}{\CatDec{-0}{00}{1}{38}} &  &  & \\
\CatCell{0}{l}{DDO 169NW} & \CatCell{1}{c}{\CatCoord{131519.2}{+473218}} & \CatCell{2}{c}{\CatDec{00}{00}{4}{22}\CatSource{\src{d}{68}}} & \CatCell{3}{l}{TRGB} & \CatCell{4}{c}{\CatKFlag\CatDec{0}{00}{6}{32}\CatSource{\src{k}{68}}} & \CatCell{5}{c}{\CatInt{-000}{242}\CatPM \CatErrInt{00}{2}\CatSource{\src{v}{68}}} & \CatCell{6}{c}{\CatDec{-0}{00}{0}{27}} & \CatCell{7}{l}{NGC 4736} &  & \CatCell{9}{c}{\CatDec{000}{0}{4}{0}} & \CatCell{10}{c}{\CatInt{-000}{-20}\CatPM \CatErrDec{00}{0}{5}{4}} & \CatCell{11}{c}{\CatDec{000}{00000}{0}{19}}\\
\addlinespace[2pt]
\CatCell{0}{l}{DDO 181} & \CatCell{1}{c}{\CatCoord{133953.8}{+404421}} & \CatCell{2}{c}{\CatDec{00}{00}{3}{04}\CatSource{\src{d}{69}}} & \CatCell{3}{l}{TRGB} & \CatCell{4}{c}{\CatDec{0}{00}{7}{54}\CatSource{\src{k}{69}}} & \CatCell{5}{c}{\CatInt{-000}{214}\CatPM \CatErrInt{00}{2}\CatSource{\src{v}{69}}} & \CatCell{6}{c}{\CatDec{-0}{00}{-0}{87}} & \CatCell{7}{l}{NGC 4736} & \CatCell{8}{c}{\CatDec{-0}{00}{-0}{99}} &  &  & \\
\CatCell{0}{l}{DDO 183} & \CatCell{1}{c}{\CatCoord{135051.1}{+380116}} & \CatCell{2}{c}{\CatDec{00}{00}{3}{23}\CatSource{\src{d}{70}}} & \CatCell{3}{l}{TRGB} & \CatCell{4}{c}{\CatKFlag\CatDec{0}{00}{7}{52}\CatSource{\src{k}{70}}} & \CatCell{5}{c}{\CatInt{-000}{188}\CatPM \CatErrInt{00}{2}\CatSource{\src{v}{70}}} & \CatCell{6}{c}{\CatDec{-0}{00}{-0}{79}} & \CatCell{7}{l}{NGC 4736} &  & \CatCell{9}{c}{\CatDec{000}{0}{182}{8}} & \CatCell{10}{c}{\CatInt{-000}{-26}\CatPM \CatErrDec{00}{0}{2}{8}} & \CatCell{11}{c}{\CatDec{000}{00000}{14}{63}}\\
\CatCell{0}{l}{UGC 8833} & \CatCell{1}{c}{\CatCoord{135448.7}{+355015}} & \CatCell{2}{c}{\CatDec{00}{00}{3}{19}\CatSource{\src{d}{71}}} & \CatCell{3}{l}{TRGB} & \CatCell{4}{c}{\CatDec{0}{00}{7}{39}\CatSource{\src{k}{71}}} & \CatCell{5}{c}{\CatInt{-000}{221}\CatPM \CatErrInt{00}{2}\CatSource{\src{v}{71}}} & \CatCell{6}{c}{\CatDec{-0}{00}{-0}{89}} & \CatCell{7}{l}{NGC 4736} &  & \CatCell{9}{c}{\CatDec{000}{0}{302}{8}} & \CatCell{10}{c}{\CatInt{-000}{+7}\CatPM \CatErrDec{00}{0}{2}{8}} & \CatCell{11}{c}{\CatDec{000}{00000}{1}{76}}\\
\CatBottomRule
\end{tabular}\par}
\vspace{6pt}
\begin{minipage}{\textwidth}
\footnotesize Notes. Superscript reference numbers identify the recorded sources of distances $D$, photometric inputs to $\log L_K$, and heliocentric velocities $V_h$. The quantities and conventions are as in Table~\ref{tab:main}.\par
\smallskip\noindent\textit{References.} \textbf{3} \citet{src2003AA401483H}.\allowbreak\enspace \textbf{5} \citet{Karachentsev2013}.\allowbreak\enspace \textbf{7} \citet{Huchra2012}.\allowbreak\enspace \textbf{10} \citet{src2010ApJ716792F}.\allowbreak\enspace \textbf{13} \citet{Skrutskie2006}.\allowbreak\enspace \textbf{16} \citet{Anand2021}.\allowbreak\enspace \textbf{21} \citet{src2008MNRAS3861667B}.\allowbreak\enspace \textbf{29} \citet{Li2026a}.\allowbreak\enspace \textbf{43} \citet{src1986AAS63323H}.\allowbreak\enspace \textbf{44} \citet{src1998AAS128459M}.\allowbreak\enspace \textbf{58} \citet{src1997ApJ476127Y}.\allowbreak\enspace \textbf{59} \citet{src1991AA246349B}.\allowbreak\enspace \textbf{60} \citet{src1996AA309687B}.\allowbreak\enspace \textbf{61} \citet{src2016AA596A86P}.\allowbreak\enspace \textbf{62} \citet{src2001AA366428K}.\allowbreak\enspace \textbf{63} \citet{src2009MNRAS400743K}.\allowbreak\enspace \textbf{64} \citet{src2000PASP1121008J}.\allowbreak\enspace \textbf{65} \citet{src1981ApJS47139F}.\allowbreak\enspace \textbf{66} \citet{src2000AJ1202975S}.\par
\end{minipage}
\end{table*}

\subsection{Local Volume galaxies}
\label{sec:lv_galaxies}

Of the 1678 galaxies in the June 2026 LVGDB, 1657 have positions, distances and $K$-band luminosities. Within 13 Mpc there are 1571 such galaxies, including 1413 dwarfs with $L_K<10^9\,L_\odot$. These operational cuts do not define a complete census or a unique dwarf mass class. We keep targets and disturbers fixed when varying masses and distances, irrespective of velocity availability.

Table~\ref{tab:main} lists 23 candidate associations (56 galaxies, 33 links) compiled from the recorded luminosity-based hierarchy of LVGDB, guided by the nominal distance and luminosity limits and requiring heliocentric velocities for both members of a link. Several systems were studied earlier \pasacitep{Tully2002,Tully2006,KarachentsevMakarov2008,MakarovUklein2012,KarachentsevKashibadze2021,Cannon2014}. The compilation retains the recorded hierarchy, unlike the recalculated catalogue-wide rankings (Appendix~\ref{app:sample_distance}). Table~\ref{tab:subgroups} gives seven examples of dwarf subsystems in larger groups.

\hypertarget{sourcebib:UGC_TRGB_inprep}{}
Distances to 36 of the 56 principal galaxies are based on the TRGB (\citealt{Lee1993,Anand2021}). We adopt the revised EDD zero point (\url{https://edd.ifa.hawaii.edu/}, $-0.05$ mag in modulus) for 367 entries matched to the same optical HST measurements in the old and revised tables (1 December 2026). Independent TRGB measurements and seven ambiguous matches retain their adopted distances. Recent HST measurements give 4.40 and 4.43 Mpc for UGC~6451 and UGC~6456 (L.~Makarova et al., in preparation).

For DDO~68 the adopted distance remains 12.74 Mpc from \pasacitet{Cannon2014}. For DDO~68-C we use the recent TRGB measurement of \pasacitet{Correnti2025}. The data for dw0741+4005 are the ELVES-Dwarf SBF distance \pasacitep{Li2026a} and the velocity measured by \pasacitet{Chazov2026}. The remaining distance estimates use surface-brightness fluctuations (SBF), the Tully--Fisher relation (TF), numerical action models (NAM), group membership (mem) or brightest stars (BS) \pasacitep{Tonry2001,Carlsten2022,TullyFisher1977,Shaya2017,KarachentsevPopova2024}.

\hypertarget{sourcebib:LVG_K2012}{}
LVGDB gives measured $K$ magnitudes for 38 of the 71 galaxies in Tables~\ref{tab:main} and \ref{tab:subgroups}, and estimates the other 33 (asterisks) from optical photometry with a morphology-dependent colour transformation \pasacitep{Karachentsev2013}. We recalculate $L_K$ at fixed flux. For UGC~6451 and UGC~6456, $\log_{10}(L_K/L_\odot)=7.45$ and 7.62, assuming original luminosities at 4.70 and 4.63 Mpc, respectively.

\label{sec:elves_sample}
Cross-matching the 39 ELVES-Dwarf hosts and 207 candidates \pasacitep{Li2026a,Li2026b} with LVGDB and applying our dwarf selection to both hosts and candidates leaves 21 confirmed satellites, four rejected and two unclassified candidates. Of these, 15 confirmed and four rejected candidates enter our in-footprint comparison (Appendix~\ref{app:sample_distance}).

\begin{figure*}[!t]
\centering
\includegraphics[width=0.98\textwidth]{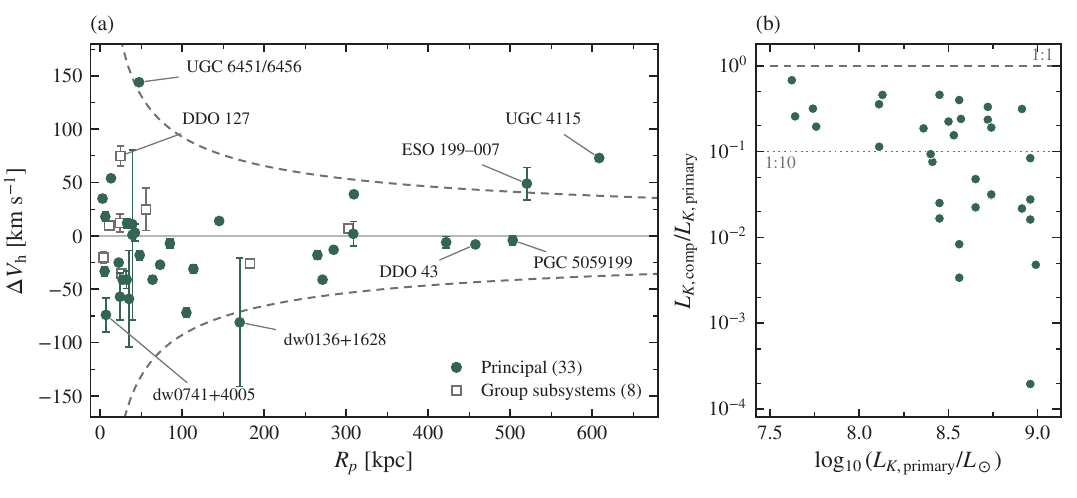}
\caption{Kinematics and luminosities of nearby dwarf associations. (a) Signed heliocentric velocity differences and projected separations of the 33 principal links (filled circles) and eight links in larger groups (open squares). Vertical bars give the quoted velocity uncertainties. Dashed curves illustrate the escape-speed scale of a $10^{11}M_\odot$ point mass, comparable to the characteristic projected mass scale and not a binding test. Selected links are identified by name. (b) Companion-to-primary $K$-band luminosity ratios as a function of primary $K$-band luminosity for the 33 principal links. The dashed and dotted horizontal lines mark luminosity ratios of 1:1 and 1:10, respectively.}
\label{fig:phase_space}
\end{figure*}

\subsection{Tidal ranking and mass estimates}
\label{sec:tidalranking}

The LVGDB tidal index is \pasacitep{Karachentsev2013}
\begin{equation}
 \Theta_1(i)=\max_{n\ne i}\left[\log_{10}\frac{L_{K,n}/L_\odot}{(D_{in}/\mathrm{Mpc})^3}\right]-10.96,
 \label{eq:tidalindex}
\end{equation}
where $D_{in}$ is the spatial separation. In the generalised ranking the MD of galaxy $i$ maximises $W_j/r_{ij}^3$, with luminosity or mass weight $W_j$. For angular separation $\phi_{ij}$,
\begin{equation}
 r_{ij}^2=D_i^2+D_j^2-2D_iD_j\cos\phi_{ij}.
 \label{eq:r3d}
\end{equation}
Two dwarfs form a link if either is the MD of the other, counting reciprocal assignments once. A new link is absent from the luminosity ranking of the same sample. An MD exists even if all tidal contributions are weak. We impose no minimum $\Theta_1$, and a link does not establish physical association or binding.

We infer model halo masses from the stellar-to-halo mass relation (SHMR), adopting $M_\star/L_K=0.6\,M_\odot/L_\odot$ \pasacitep{McGaughSchombert2014,KarukesSalucci2017}. We invert the $z=0$ $M_{200\mathrm{c}}$ relation of \pasacitet{Moster2013} (M13) and use the $z=0.1$ conditional mean of $\log M_{\rm vir}$ at fixed $M_\star$ from \pasacitet{RodriguezPuebla2017} (RP17). Unlike the multi-epoch M13 prescription for satellites, this common weight does not reconstruct their infall masses and redshifts. A similar conversion was used for more massive LV galaxies \pasacitep{Olex2026}.

For equation (66) of RP17 we use the constant $-1/2$ in place of the printed $+1/2$, following the form of \pasacitet{Behroozi2010} and the correction reported by \pasacitet{Forbes2019NGC1052} and \pasacitet{Forbes2020}. This normalisation agrees with Figure 22 of RP17 and gives radii in approximate agreement with ELVES when the ELVES stellar masses are used. Both relations are extrapolated at low stellar masses and, for the most luminous galaxies, can yield extreme high-mass weights. RP17 virial masses are converted to $M_{200\mathrm{c}}$ with a Navarro--Frenk--White (NFW) profile, adopting a representative fixed concentration $c_{\rm vir}=10$ and a virial overdensity of 101 relative to the critical density. The model halo radius is
\begin{equation}
 R_{200\mathrm{c}}=\left(\frac{GM_{200\mathrm{c}}}{100H_0^2}\right)^{1/3},
 \label{eq:r200c}
\end{equation}
with $H_0=70\,\mathrm{km\,s^{-1}\,Mpc^{-1}}$ for all SHMR radii. These inferred masses and radii, denoted by a superscript SHMR where needed, are distinct from the group masses and radii in TNG.

\label{sec:projected_diagnostics}
We calculate $R_p=D_1\phi_{12}$ (angle in radians), using the distance to the adopted primary, or to the nominally brighter member in catalogue-wide comparisons. Velocities are heliocentric unless specified otherwise. The projected orbital-mass scale is \pasacitep{BahcallTremaine1981}
\begin{equation}
 M_p=\frac{16}{\pi G}R_p(\Delta V_{\rm h})^2.
 \label{eq:projectedmass}
\end{equation}
The orbital interpretation assumes test particles bound to a dominant central mass, random orientations and $\langle e^2\rangle=1/2$. For links of uncertain membership, $M_p$ is a projected mass scale.

For an isolated pair of point masses, we compare the projected minimum mass required for binding with the sum of the inferred halo masses,
\begin{equation}
 M_{\min,\mathrm{proj}}=\frac{R_p(\Delta V_{\rm h})^2}{2G},\qquad
 \mathcal R=\frac{M_{\min,\mathrm{proj}}}{M_{200\mathrm{c},1}^{\rm SHMR}+M_{200\mathrm{c},2}^{\rm SHMR}}.
 \label{eq:massratio}
\end{equation}
At small angular separations, with nearly parallel sightlines and negligible perspective effects, $R_p$ and $|\Delta V_{\rm h}|$ approximate lower bounds on the spatial separation and relative speed. Values $\mathcal R>1$ identify pairs whose inferred mass falls below the projected minimum in this model. Smaller values are compatible with binding. The diagnostic depends on the SHMR, projection and surrounding potential. We denote the projected separation in units of the model halo radius of the brighter galaxy by $X=R_p/R_{200\mathrm{c},1}^{\rm SHMR}$ in the catalogue-wide and mock comparisons.

\label{sec:distance_errors}
We examine distance uncertainties under two prescriptions: a reference model with method-dependent uncertainty floors and a broad model with larger statistical and shared calibration errors (Appendix~\ref{app:sample_distance}, Table~\ref{tab:distance-error-models}). In each realisation the tidal ranking is recalculated over the full disturber set using the same distances for all mass prescriptions. The fraction of realisations in which a galaxy retains its MD measures the stability of the assignment. We also test the improvement expected from more precise distances to selected galaxies, adopting statistical modulus errors of 0.05 mag while retaining the shared calibration uncertainty.
\section{Dwarf galaxy associations in the Local Volume}
\label{sec:results}

\begin{table}[!ht]
\centering
\caption{Characteristic properties of the principal dwarf galaxy systems.}
\label{tab:medians}
\footnotesize
\setlength{\tabcolsep}{3pt}
\let\toprule\CatTopRule
\let\midrule\CatMidRule
\let\bottomrule\CatBottomRule
\begin{tabular*}{\columnwidth}{@{\extracolsep{\fill}}lcc@{}}
\toprule
Quantity & Unit & Value\\
\midrule
\multicolumn{3}{@{}l}{\textit{Primary galaxies ($N=23$)}}\\
$D$ & Mpc & $6.43$\\
$\log_{10}(L_{K,\mathrm{primary}}/L_\odot)$ & --- & $8.50$\\
$\Theta_j$ & --- & $-0.78$\\[2pt]
\multicolumn{3}{@{}l}{\textit{Galaxy links ($N=33$)}}\\
$\log_{10}(L_{K,\mathrm{comp}}/L_\odot)$ & --- & $7.33$\\
$R_p$ & kpc & $64$\\
$|\Delta V_h|$ & $\mathrm{km\,s^{-1}}$ & $31$\\
$T_{\mathrm{cross}}$ & Gyr & $2.01$\\
$M_p$ & $10^{10}\,M_\odot$ & $4.50$\\
$M_p/L_{K,\mathrm{primary}}$ & $M_\odot/L_\odot$ & $123$\\
\bottomrule
\end{tabular*}
\vspace{2pt}
\begin{minipage}{\columnwidth}\scriptsize All values are medians except the crossing-time scale $T_{\mathrm{cross}}$, calculated as the ratio of the median $R_p$ to the median $|\Delta V_h|$. The density index $\Theta_j$ is recalculated at the adopted distances.\end{minipage}
\end{table}

\subsection{Spatial and kinematic properties}

Of the 23 associations in Table~\ref{tab:main}, 16 are pairs and seven contain three or more galaxies. The separations of the 33 links range from 2.7 to 608.6 kpc in projection. The median $R_p$ and $|\Delta V_h|$ are 64 kpc and $31\,\mathrm{km\,s^{-1}}$ (Table~\ref{tab:medians}), giving a characteristic crossing-time scale of 2.01 Gyr from their ratio.

Figure~\ref{fig:phase_space}a shows the distribution of projected separations and velocity differences, including the eight links in Table~\ref{tab:subgroups}. The pair UGC~6451/6456 stands out by its large velocity difference at a small separation (Section~\ref{sec:projected_results}). The faint dwarf dw0741+4005 differs in velocity from DDO~46 by $-74\,\mathrm{km\,s^{-1}}$ at only 6.9 kpc in projection. UGC~4115 and ESO~199--007 lie far from DDO~47 and ESO~154--023, respectively. For eight links $|\Delta V_h|$ does not exceed twice its quoted uncertainty. With distance and velocity errors included, the medians of the simulated sample-median $M_p$ distributions are $(5.03,5.04)\times10^{10}\,M_\odot$ for the reference and broad prescriptions, respectively (Appendix~\ref{app:sample_distance}).

Two additional spheroidal dwarfs, Dw~1301--1627 and Dw~1309--1721, may belong to the association around DDO~161 \pasacitep{KarachentsevMore2025}.

The companions are typically an order of magnitude fainter than the primaries, with exceptions such as UGC~6451/6456 (Figure~\ref{fig:phase_space}b, Table~\ref{tab:medians}). UGC~2684, although fainter than UGC~2716, contains more H\,I. For the 29 principal galaxies with usable W1 and H\,I data, atomic gas including helium constitutes a median 71\% of the measured stellar-plus-atomic-gas mass (Appendix~\ref{app:wise}, Figure~\ref{fig:wise-mass}).

\begin{figure}[!t]
\centering
\includegraphics[width=\columnwidth]{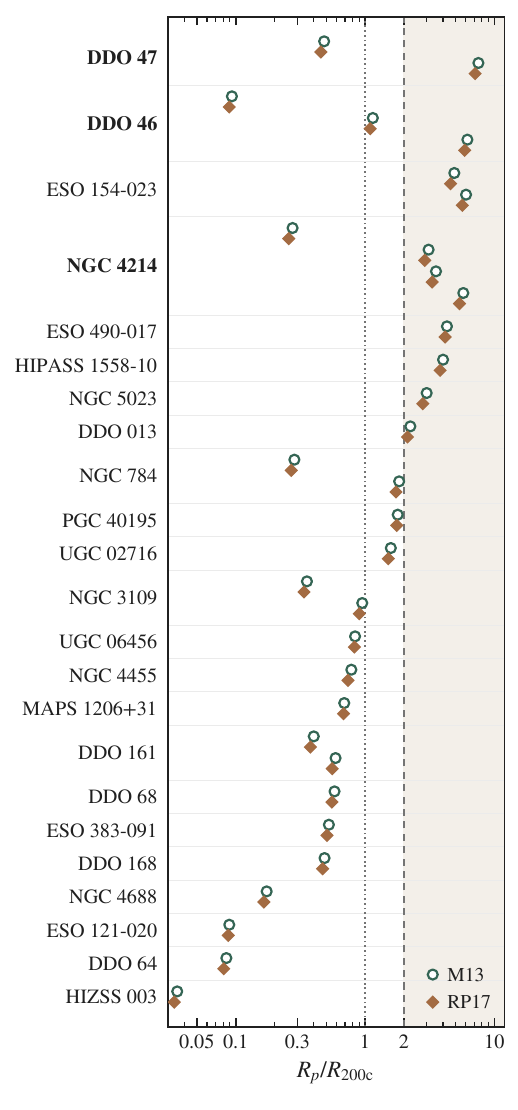}
\caption{Projected separations of the 33 principal links, grouped by the 23 primaries and expressed in units of the inferred $R_{200\mathrm{c}}$ of each primary. The primaries are ordered by the largest separation in units of the M13 halo radius. Bold labels identify DDO~46, DDO~47 and NGC~4214. For each companion, a line joins the two SHMR estimates (RP17 with $c_{\rm vir}=10$), separated vertically for clarity. Rows with several companions are given additional vertical space for clarity. Dotted and dashed vertical lines indicate one and two model halo radii, respectively, with the region beyond two radii shaded. The radii are model-dependent.}
\label{fig:halo_scales}
\end{figure}

The median $M_p$ is $4.50\times10^{10}\,M_\odot$, with a central 68\% bootstrap interval of $(3.37\text{--}6.30)\times10^{10}\,M_\odot$ from resampling associations. The median individual $M_p/L_{K,\mathrm{primary}}$ is $123\,M_\odot/L_\odot$. The primaries typically inhabit regions of low luminosity density ($\Theta_j=-0.78$ at the median). We recalculate this index from eligible neighbours within 1 Mpc, excluding the primary, using the cosmic mean $4.28\times10^8\,L_\odot\,\mathrm{Mpc}^{-3}$ \pasacitep{Karachentsev2013}.

Close and distant companions often occur around the same dwarf (Figure~\ref{fig:halo_scales}). Around DDO~46 their projected separations are 6.9, 84.9 and 457.6 kpc. NGC~4190 lies 24.0 kpc from NGC~4214, while its three other companions lie at 271--503 kpc. The ELVES-confirmed satellite KK~65 lies within the model halo radius of DDO~47 in projection, whereas UGC~4115 is nearly eight M13 radii away.

Eleven of the 33 links extend beyond twice the inferred halo radius in both SHMRs. Their median number remains 11 with distance errors and independent scatters of 0.2 dex in stellar mass-to-light ratio and up to 0.5 dex in halo mass at fixed stellar mass. Tripling the inferred masses still leaves nine. Omitting the two links not recovered on the revised scale (Appendix~\ref{app:sample_distance}) lowers the median $R_p$ to 48 kpc, but leaves $M_p/L_{K,\mathrm{primary}}$ at 123 and 10/31 links beyond two radii in both models. The median $M_p$ is $1.02\times10^{11}\,M_\odot$ for links beyond two radii in both models and $3.16\times10^{10}\,M_\odot$ for links within one radius in both models. The larger separations of the outer companions offset their smaller median velocity differences.

\subsection{Companions inferred from galaxy masses}
\label{sec:lv_mass_results}

Consider two disturbers differing in luminosity by a factor of 100. In the luminosity ranking the brighter galaxy dominates at a distance less than 4.64 times that of the fainter one. In the low-mass limit of M13, $M_h\propto L_K^{0.421}$ at fixed stellar mass-to-light ratio, and the distance ratio falls to 1.91 if both disturbers lie in this regime. Weighting by $L_K^{0.6}$ gives 244 nominal dwarf links (excluding the Milky Way), close to the M13 count but not necessarily the same assignments.

At the nominal distances, excluding the Milky Way and retaining the same sample of dwarf galaxies, the number of dwarf--dwarf links in the LV rises from 96 for luminosity weighting to 246 for M13 and 269 for RP17. For links with measured radial velocities of both galaxies, the corresponding numbers are 46, 129 and 143.

In the M13 ranking, 233 dwarfs whose luminosity-based MD lay outside the fixed dwarf sample acquire a dwarf MD within it. The corresponding number for RP17 is 263. None of the 128 dwarfs initially assigned to another dwarf acquires an MD outside the sample.

The excess persists when distances are perturbed. Including the Milky Way, with no additional mass scatter, the median SHMR-to-luminosity count ratios are 2.95 (2.70--3.25) and 3.34 (3.07--3.68) for M13 and RP17 in the reference model, rising to 3.19 (2.88--3.57) and 3.67 (3.31--4.09) in the broad model. Parentheses give central 68\% intervals from paired rankings at the same perturbed distances.

At the nominal distances the excess remains when we exclude galaxies with membership distances from both the links and the disturber set, or when both members have TRGB distances (25, 63 and 71 links, retaining all disturbers). The result also persists with alternative $K$-band measurements for DDO~46 and DDO~47 (Appendix~\ref{app:sample_distance}).

The 46 luminosity-selected links and 76 additions common to both SHMRs (nominal distances, no Milky Way, both velocities measured) have median projected separations of 81 and 205 kpc. Their difference of 124 kpc has a 95\% bootstrap interval of 20--205 kpc, resampling connected components at fixed measurements. In M13 halo radii of the brighter galaxy the medians are 1.09 and 3.06, with 51 of the 76 new links beyond two radii.

The corresponding median absolute velocity differences are 40 and 45.5 $\mathrm{km\,s^{-1}}$. Their difference of 5.5 $\mathrm{km\,s^{-1}}$ has a 95\% interval of $-20.5$ to $37\,\mathrm{km\,s^{-1}}$.

\subsection{Comparison with observed satellite systems}
\label{sec:elves_results}

Within the available ELVES-Dwarf footprint, the luminosity ranking recovers 11 of 15 confirmed assignments at nominal distances without the Milky Way, and each SHMR recovers nine. All three rankings assign two of four rejected candidates to their proposed hosts.

Distance perturbations do not establish improved discrimination with either SHMR. For M13, including the Milky Way in the reference model, the difference between confirmed and rejected recovery fractions changes by $-0.4$ percentage points (95\% interval $-13.7$ to $+9.8$, 20,000 paired bootstrap resamples of ten hosts, excluding draws lacking either class). The sample is small and the catalogues share some distance measurements.

Eight primaries occur in both samples, with 18 LV links (including NGC~4707--UGC~7950 from Table~\ref{tab:subgroups}) and 17 confirmed ELVES satellites. The 11 common links have a median projected separation of 39 kpc, compared with 458 kpc for the seven unmatched links, all beyond two ELVES model radii. Of the 18 links, archived coverage flags place eight inside and four outside the footprint, with six unknown. Non-matches outside the search area do not establish distinct haloes. Of particular interest are NGC~1311 and UGC~4115, classified by ELVES as independent hosts, not satellites of ESO~154--023 and DDO~47.

\begin{figure}[!t]
\centering
\includegraphics[width=\columnwidth]{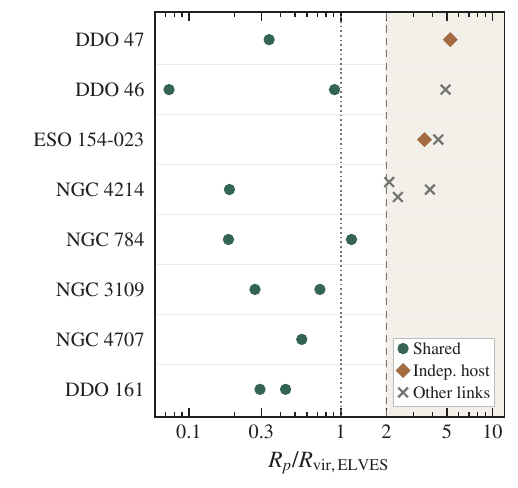}
\caption{The 18 LV links around the eight primaries shared by our sample and ELVES-Dwarf, in units of the ELVES model virial radii. Circles denote confirmed satellites of the same host, diamonds independent ELVES hosts and crosses other links without a matching assignment. The dotted and dashed vertical lines mark one and two model virial radii, respectively. The region beyond two radii is shaded.}
\label{fig:elves_scales}
\end{figure}

All ten links within one ELVES model radius have a confirmed counterpart assigned to the same host (Figure~\ref{fig:elves_scales}). Median separations in units of this radius are 0.34 and 3.87 for the common and unmatched LV links.

\section{Dwarf associations and their dark matter haloes}
\label{sec:physical_nature}

\subsection{Cosmological simulations}
\label{sec:tng_data}

We use the $z=0$ group catalogues (snapshot 99) of IllustrisTNG \pasacitep{TNGDataRelease2019}, primarily TNG50-1 (51.7 Mpc on a side, baryonic mass resolution $8.5\times10^4M_\odot$, \citealt{TNG50Pillepich2019,TNG50Nelson2019}). TNG50-2 and TNG50-3 share its initial phases at lower resolution, while TNG100-1 covers a larger volume (110.7 Mpc, $1.4\times10^6M_\odot$, \citealt{TNGPillepich2018,TNGSpringel2018,TNGNelson2018,TNGNaiman2018,TNGMarinacci2018}). We select luminous, physical SUBFIND subhaloes with at least 100 particles of type 4 ($N_4\geq100$), applying the same dwarf luminosity limit as in the LV. This resolution proxy can include wind-phase particles. We also compare runs using common stellar-mass and luminosity cuts (Appendix~\ref{app:sample_distance}).

The simulation catalogues provide galaxy positions, peculiar velocities, stellar and total bound subhalo masses, and parent halo membership. We use the first subhalo of each friends-of-friends (FoF) group as its central and the catalogue spherical-overdensity mass $M_{200\mathrm{c}}$ and radius $R_{200\mathrm{c}}$ (mean enclosed density $200\rho_{\rm crit}$). FoF membership identifies the parent group. The binding energy of individual pairs is not determined by this classification. \label{sec:tng_calibration} For dwarf satellites within the catalogue $R_{200\mathrm{c}}$ of their group centre and with their own central in the disturber sample, we compare how often each mass prescription identifies the central as the MD. We also compare the fraction of dwarf links within a common FoF group.

For links selected by either luminosity or bound mass, we evaluate the same dimensionless point-mass tidal proxy,
\begin{equation}
 \mathcal T_{\max}=\frac{G\max(M_{{\rm sub},i},M_{{\rm sub},j})}{H_{0,\rm TNG}^2r_{ij}^3},
 \label{eq:tidal_strength}
\end{equation}
where $H_{0,\rm TNG}=67.74\,\mathrm{km\,s^{-1}\,Mpc^{-1}}$. Taking the larger bound mass makes this quantity independent of the direction of the MD assignment. For a point mass equal to $M_{200\mathrm{c}}$, Equations~\eqref{eq:r200c} and \eqref{eq:tidal_strength} give $\mathcal T_{\max}=100(R_{200\mathrm{c}}/r)^3$ at a common $H_0$, so a threshold of 10 corresponds to $2.15R_{200\mathrm{c}}$. Bound subhalo masses need not satisfy this correspondence, and the proxy is not the full tidal tensor.

\label{sec:mock_lv}
To compare projected separations and velocities for galaxies with known halo membership, we construct synthetic LV catalogues within 13 Mpc of eight Milky Way analogues in TNG50-1 and 24 in TNG100-1. For each observer the experiment uses six LV--TNG catalogue pairs matched in luminosity and distance on the original June 2026 LV donor scale. We transfer the original distance-error realisations to the simulated galaxies, rescale luminosities at fixed flux and recalculate SHMR masses, keeping the dwarf sample and bound masses fixed. These catalogues do not enter the revised observed ranking. We compare projected diagnostics for pairs separated by at most $10^\circ$ with measured velocities for both LV counterparts under the reference error prescription. The relative line-of-sight velocities include observer-relative peculiar motion and Hubble recession at the true distances,
\begin{equation}
 V_{{\rm los},i}=(\boldsymbol v_i-\boldsymbol v_{\rm obs})\cdot\boldsymbol n_i+H_{0,\rm TNG}D_{i,\rm true},
 \label{eq:mock_velocity}
\end{equation}

where $\boldsymbol n_i$ is the line-of-sight unit vector. Velocities are held fixed under distance perturbations. Matching counts in distance and luminosity bins does not ensure identical distributions within bins or identical environments. The spheres can overlap, and resampling does not yield independent cosmic volumes. Neither survey completeness nor velocity distributions are matched. To examine the influence of more distant neighbours we extend the disturber set to 20 Mpc, keeping the matched targets and nominal distances fixed. Appendix~\ref{app:sample_distance} gives the catalogue selection and matching details.

\begin{figure*}[t]
\centering
\includegraphics[width=0.98\textwidth]{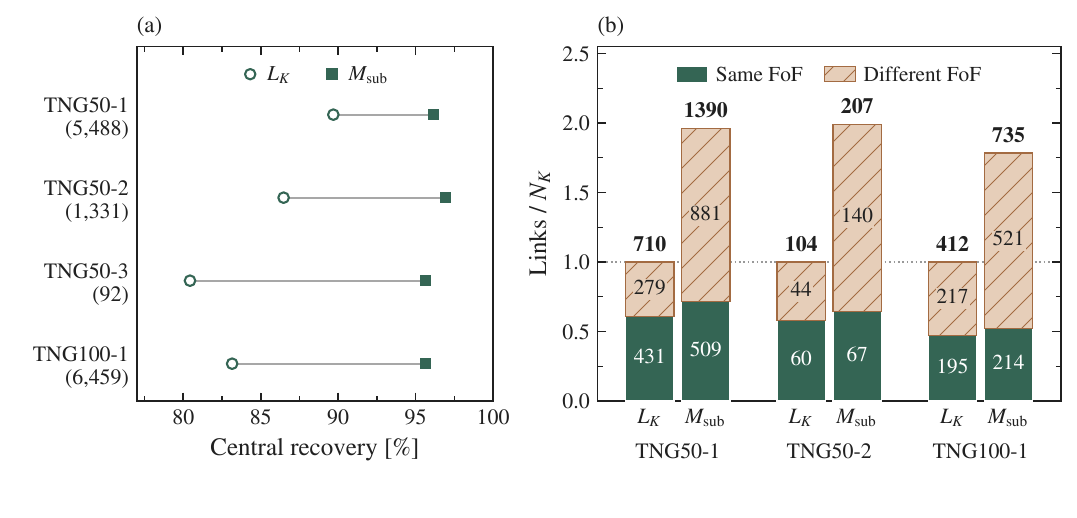}
\caption{Central galaxies and FoF membership in the full simulation volumes ($N_4\geq100$). (a) Fraction of dwarf satellites within the catalogue $R_{200\mathrm{c}}$ whose MD is their own central, among satellites with their central included in the analysis. Parentheses give the denominators. The two weights are $L_K$ and bound subhalo mass $M_{\rm sub}$. (b) Numbers of dwarf--dwarf links relative to the luminosity-based count $N_K$ in each run, separated by common or distinct FoF membership. Labels within the bars give the counts by FoF membership, and labels above the bars give the totals. TNG50-3 has no luminosity-based dwarf--dwarf links and is omitted from (b).}
\label{fig:halo_structure}
\end{figure*}

\subsection{Central galaxies and halo membership}
\label{sec:halo_recovery_results}

For dwarf satellites within their group $R_{200\mathrm{c}}$ with their central among the disturbers, bound masses recover the central as MD in 95.6--96.9\% of cases across the four runs, against 80.4--89.7\% with luminosities (Figure~\ref{fig:halo_structure}a). With common stellar-mass and luminosity cuts, the ranges are 95.4--96.8\% and 83.1--89.0\% in the three higher-resolution runs.

Most additions, however, join dwarfs in distinct FoF groups (Figure~\ref{fig:halo_structure}b). In TNG50-1 bound-mass weighting adds 706 links and removes 26 (710 to 1390), with 617 of the 706 additions crossing FoF boundaries. The same-FoF fraction falls from 60.7 to 36.6\%. The corresponding cross-FoF additions are 96/107 in TNG50-2 and 306/341 in TNG100-1, or 75/82, 47/51 and 305/339 in the three runs with common cuts.

Over 98\% of the bound-mass cross-FoF links in these runs join two centrals. Substituting catalogue $M_{200\mathrm{c}}$ for central masses while retaining satellite bound masses leaves 97.9--98.5\% of MD assignments unchanged and gives 621/713, 93/106 and 295/331 cross-FoF additions. TNG50-3 has too few dwarf links for this comparison.

\begin{figure}[!t]
\centering
\includegraphics[width=\columnwidth]{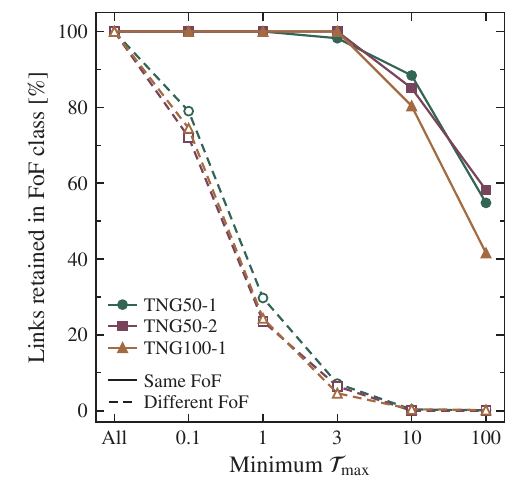}
\caption{Fraction of dwarf links selected by bound subhalo mass with point-mass tidal scale $\mathcal T_{\max}$ at or above each indicated threshold, for true separations and $N_4\geq100$. The sampled thresholds are shown at equal graphical intervals, with All denoting the uncut sample. Each curve is normalised to the uncut count for its FoF class. Solid lines represent links within one group and dashed lines links across different groups. TNG50-3 has only one bound-mass link and is omitted.}
\label{fig:tidal_strength}
\end{figure}

\subsection{Tidal environments within and between haloes}
\label{sec:strength_results}

How strong is the tidal contribution of a neighbour in a separate halo? In TNG50-1 the median $\mathcal T_{\max}$ of bound-mass links is 161 within one FoF group and only 0.42 between groups (Equation~\eqref{eq:tidal_strength}). TNG50-2 and TNG100-1 show the same contrast (Figure~\ref{fig:tidal_strength}).

The median gap between the two highest logarithmic tidal scores is 0.32--0.39 dex for cross-FoF links and 1.70--1.85 dex for same-FoF links in the three runs, using the larger gap for reciprocal assignments. These estimates use true separations without distance or mass errors.

Only 128 of 617, 16 of 96 and 55 of 306 new cross-FoF links in TNG50-1, TNG50-2 and TNG100-1 have $\mathcal T_{\max}\geq1$. About four fifths lie below unity. At $\mathcal T_{\max}\geq10$, only 1/66, 0/7 and 1/23 remaining additions cross FoF boundaries.

At $\mathcal T_{\max}\geq10$, the bound-mass to luminosity count ratio decreases from 1.96 to 1.14 in TNG50-1 and reaches 1.06 and 1.09 in TNG50-2 and TNG100-1. The Jaccard index (intersection over union) rises from 0.47--0.52 to 0.82--0.84. The tidal proxy has the same mass and distance dependence as the bound-mass ranking, so it is the independent FoF labels that establish group membership.

The classical condition $\Theta_1>0$ (Equation~\eqref{eq:tidalindex}) also favours same-FoF links: 377/385, 55/55 and 150/152, accepting either directed assignment at true separations. It retains all recovered inner-satellite central assignments in the four runs.

\begin{figure*}[!t]
\centering
\includegraphics[width=0.98\textwidth]{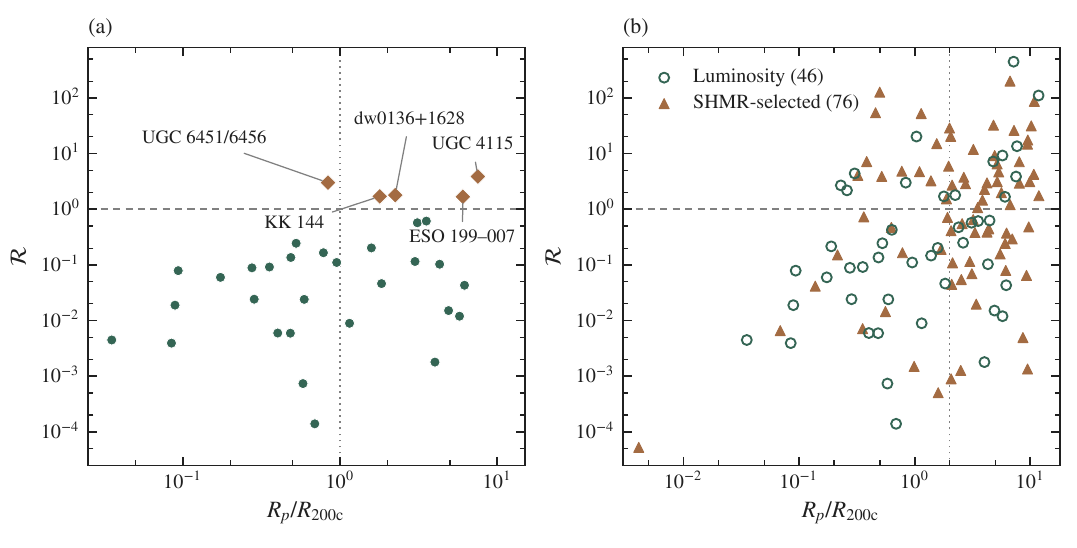}
\caption{Projected minimum two-body mass divided by the combined M13 halo masses ($\mathcal R$), as a function of projected separation in units of the model halo radius. (a) The 33 principal links, with the five nominal mass excesses ($\mathcal R>1$) marked by ochre diamonds, identified by name and listed in Table~\ref{tab:binding}. The reference radius is that of the primary. (b) The separate catalogue-wide sample of 46 luminosity-selected links and 76 additional links common to both SHMRs (SHMR-selected), requiring measured velocities and excluding the Milky Way. Here the reference radius is that of the brighter galaxy. Both axes depend on $R_p$. The panels share the same vertical scale. The horizontal line marks equality of the projected minimum mass and the inferred sum of halo masses. Vertical lines mark one model radius in (a) and two in (b).}
\label{fig:pairs}
\end{figure*}

\subsection{The influence of massive neighbours}
\label{sec:mock_results}

In the matched 13 Mpc catalogues under the reference distance prescription, the median count ratios to luminosity weighting for M13, RP17 and bound mass are 2.87, 3.38 and 3.19 in TNG50-1, and 2.37, 3.10 and 2.83 in TNG100-1. The pooled cross-FoF fractions of the additions are 48, 52 and 63\%, and 47, 52 and 60\%, respectively. The bound-mass fractions are appreciably below the 87--90\% in the full volumes. These fractions use individual prescriptions on the same matched support, distinct from the observer medians for common SHMR additions (Section~\ref{sec:projected_results}).

In the full volumes M13 instead reduces the link counts (435 versus 710 in TNG50-1, 295 versus 412 in TNG100-1). The extrapolated maximum $\log_{10}(M_{200\mathrm{c}}/M_\odot)$ in TNG50-1 is 17.09 for M13 and 15.91 for RP17. Replacing weights above the largest eligible catalogue $M_{200\mathrm{c}}$ by catalogue masses restores the M13 excess (1149 and 551 links), using $M_{200\mathrm{c}}$ for centrals with valid masses and radii and bound mass otherwise. This diagnostic retains all disturbers and is not a calibrated SHMR.

Adding disturbers at 13--20 Mpc changes the MD for a median 44.5\% of matched dwarfs with M13 and 10.6\% with luminosities in TNG50-1 (25.5 and 9.7\% in TNG100-1). Keeping the matched targets but including all eligible disturbers within 20 Mpc gives median M13 count ratios of 0.82 and 0.88, rising to 1.71 and 1.33 after catalogue-weight replacement. The bound-mass excess persists. Both luminous neighbours and extrapolated mass weights affect the hierarchy.
\section{Dynamics and spatial structure of dwarf associations}
\label{sec:binding}

\subsection{Projected separations and relative velocities}
\label{sec:projected_results}

For five of the 33 principal links the projected minimum two-body mass exceeds the sum of the inferred M13 halo masses ($\mathcal R>1$, Figure~\ref{fig:pairs}a, Table~\ref{tab:binding}). In the catalogue-wide sample (Figure~\ref{fig:pairs}b), this holds for 14/46 luminosity-selected links and 40/76 additions common to both SHMRs.

Of particular interest is UGC~6451/6456. At adopted distances of 4.40 and 4.43 Mpc, the projected separation is 47.3 kpc and the heliocentric velocity difference $144\,\mathrm{km\,s^{-1}}$. The projected minimum mass for binding in an isolated two-body model is $1.14\times10^{11}\,M_\odot$, exceeding the summed halo masses in both SHMRs. Unlike this well-measured velocity difference, that of DDO~13--dw0136+1628 only slightly exceeds its error (Table~\ref{tab:binding}). In the Local Group frame \pasacitep{KarachentsevMakarov1996}, seven principal links have $\mathcal R>1$.

For UGC~6451/6456, $\mathcal R>1$ in 96--97\% of realisations for both SHMRs, distance prescriptions and velocity frames with scatters of 0.2 dex in stellar mass-to-light ratio and 0.3 dex in halo mass, and in 81--82\% with 0.5 dex halo-mass scatter. The nominal spatial separation is 56 kpc, while the reference and broad models give median separations of 201 and 391 kpc. These conditional results use the assumed statistical modulus errors of 0.10 and 0.20 mag and shared terms of 0.04 and 0.08 mag, with velocities fixed.

\begin{table}[!t]
\centering\footnotesize
\caption{Principal links with nominal $\mathcal R>1$ using M13 and heliocentric velocities. $\sigma_{\Delta V}$ is the quadrature sum of the quoted velocity errors. Projected separations and velocities are given in Table~\ref{tab:main}.}
\label{tab:binding}
\setlength{\tabcolsep}{3pt}
\begin{tabular}{@{}lrr@{}}
\toprule
Primary -- companion & $|\Delta V_{\rm h}|/\sigma_{\Delta V}$ & $\mathcal R$ \\
\midrule
DDO 47 -- UGC 4115 & 25.8 & 3.86 \\
UGC 6456 -- UGC 6451 & 64.4 & 3.00 \\
DDO 13 -- dw0136+1628 & 1.3 & 1.79 \\
PGC 40195 -- KK 144 & 16.1 & 1.70 \\
ESO 154-023 -- ESO 199-007 & 3.2 & 1.67 \\
\bottomrule
\end{tabular}
\end{table}

In the synthetic LV catalogues, the median cross-FoF fraction over observers for additions common to both SHMRs is 51\% in TNG50-1 and 53\% in TNG100-1. Beyond two M13 halo radii both medians reach 64\%, with median paired increases of 12 and 10 percentage points (positive for 8/8 and 19/24 observers). Selecting $\mathcal R>1$ instead gives 50 and 51\%, without a positive median paired increase. Almost all same-FoF occurrences with $\mathcal R>1$ join two satellites (821/823 and 526/528, including repeats across realisations). For all same-FoF satellite--satellite occurrences in this comparison, median parent halo masses are $1.42\times10^{13}$ and $3.83\times10^{13}\,M_\odot$. Motion in these larger potentials may contribute to the relative velocities. For luminosity-selected reference links, median separations are 160/174 kpc (LV/TNG50-1) and 210/216 kpc (LV/TNG100-1), with velocity differences of 54/84 and 47/97 km s$^{-1}$. The velocity differences in these mock samples are larger than in their LV counterparts.

\begin{figure}[!t]
\centering
\includegraphics[width=\columnwidth]{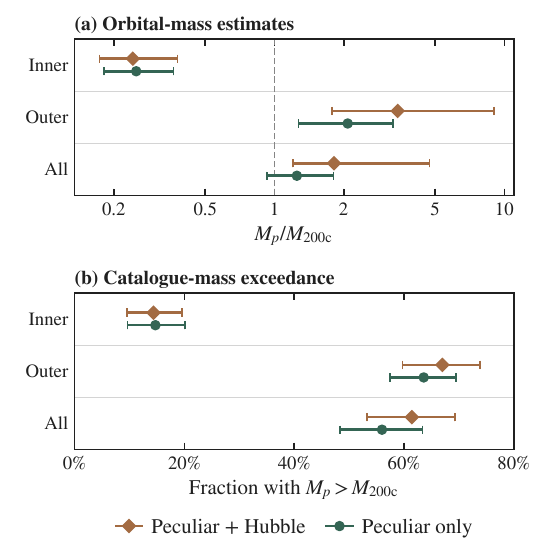}
\caption{Projected orbital-mass estimates for the 51 selected TNG50-1 centrals using inner same-FoF companions within $R_{200\mathrm{c}}$ (Inner), companions in other FoF groups (Outer) and both sets together (All). (a) Median across hosts of the individual medians over 8192 orientations. (b) Mean across hosts of the individual fractions of orientations giving $M_p>M_{200\mathrm{c}}$. Bars indicate 95\% host-bootstrap intervals. The dashed line in (a) marks equality with the catalogue halo mass.}
\label{fig:orbital_hosts}
\end{figure}

Do the projected masses of loose dwarf associations trace their primary haloes? We examine 51 of the 8132 TNG50-1 dwarf centrals with valid catalogue halo masses and radii (0.63\%): the brighter members of bound-mass links with same-FoF companions within $R_{200\mathrm{c}}$ and with companions in other groups. For 8192 isotropic orientations we project minimum-image separations and relative peculiar velocities, adding $H_{0,\mathrm{TNG}}\Delta r_{\mathrm{los}}$ when required. For each host and orientation we average $M_p/M_{200\mathrm{c}}$ over the relevant companions and use 50,000 host-bootstrap resamples.

With peculiar velocities alone, the medians across hosts of their orientation medians are 0.25, 2.08 and 1.25 for inner, cross-FoF and combined companions (Figure~\ref{fig:orbital_hosts}a). With the Hubble term they are 0.24, 3.44 and 1.81. The medians across hosts of their orientation-median paired increases (All minus Inner) are 0.86 and 1.61, respectively. The mean host-level fraction of orientations with $M_p>M_{200\mathrm{c}}$ rises from 15 to 56\% and from 14 to 61\%, respectively (Figure~\ref{fig:orbital_hosts}b). The 95\% interval for the combined median includes unity with peculiar velocities alone.

The median true separation of 64 cross-FoF companions is 5.36 catalogue radii, against 0.50 for 58 inner companions, although the former have smaller absolute line-of-sight peculiar velocities (16.5 against 24.1 km s$^{-1}$, medians of host medians). Scaling each outer projected separation by the ratio of the host's mean inner true separation to the outer companion's true separation, at fixed velocities, removes the positive median paired increase (both changes about $-0.03$). Only one central remains eligible with outer companions restricted to two catalogue radii.

\subsection{Resolving the spatial structure}
\label{sec:spatial_structure}

At 6 Mpc a modulus error of 0.1 mag corresponds to about 280 kpc, far exceeding the median projected separation of 64 kpc. Only NGC~3109--Antlia and NGC~3109--Antlia~B have spatial separations below 300 kpc (an illustrative scale, not a binding boundary) in over 80\% of realisations under both prescriptions (80,000 draws each). Even 0.05 mag corresponds to about 140 kpc at 6 Mpc. Much more precise relative distances are needed for the closest pairs.

In the reference mock catalogues, all new bound-mass link occurrences selected at perturbed positions with $\mathcal T_{\max}\geq10$ at true separations are same-FoF. Applying the threshold at perturbed separations instead gives 16/125 cross-FoF occurrences in TNG50-1 and 3/36 in TNG100-1 (including repeats). In the LV none of the 76 additions common to both SHMRs with measured velocities is retained in at least 80\% of realisations under both relations and distance prescriptions (Milky Way included, no extra mass scatter). Only one meets a 70\% threshold.

Only two of the 45 directed luminosity assignments recovered for the principal links meet the 80\% criterion under both distance prescriptions. Modulus errors of 0.05 mag for both members raise the count to 16 (12 distinct links), or to four assignments if only the best single target improves. These forecasts retain the Milky Way, nominal distances, shared calibration uncertainty and the same stability criterion.

Particularly promising targets are HIPASS1558--10/Dw1552--1027 and NGC~4688/KK~164, with NAM and TF distances, respectively. At statistical modulus errors of 0.05 mag for both members, the lower retention fraction across the two prescriptions rises from 15 to 98\% for the MD of Dw1552--1027 and from 9 to 84\% for KK~164. New measurements may also change the nominal separations and assignments.
\section{Discussion}
\label{sec:discussion}

\subsection{Satellites and neighbours in distinct haloes}

UGC~4115 and NGC~1311 are independent ELVES hosts (Section~\ref{sec:elves_results}). In TNG, weighting by bound mass more often recovers the centrals of inner satellites, but may also assign central dwarfs to weak disturbers several halo radii away (Figure~\ref{fig:halo_structure}). Tidal ranking alone does not establish satellite membership.

The classical tidal-index zero point corresponds approximately to the zero-velocity surface of the MD \pasacitep{Karachentsev2013,Karachentsev2014}. Both the positive index and a large $\mathcal T_{\max}$ favour common FoF membership in TNG, without establishing mutual binding.

Tidal stripping can remove much of a satellite's dark matter before appreciable stellar mass is lost \pasacitep{Wang2017Tidal}. Its SHMR mass may then exceed its bound mass, partly accounting for the different rankings. Individual stripping histories remain unexamined.

\subsection{Dwarf associations and hierarchical galaxy formation}

Multi-halo dwarf associations and their environments are known from simulations \pasacitep{Yaryura2020,Yaryura2023}. \pasacitet{Besla2018} examined projection with a stellar-mass tidal index in SDSS and Illustris. \pasacitet{Hoyer2021} used stellar masses and spatial separations in the LV, and \pasacitet{Bhattacharyya2025} dynamical masses for the five nearest massive neighbours of TNG50 field dwarfs. Here dwarfs compete with massive galaxies as disturbers, and we examine the changes in the hierarchy and FoF membership at true separations.

Pair multiplicity depends on the choice of fixed or halo-scaled separation limits \pasacitep{Chamberlain2024Pairs,Siljeg2025}. We instead vary mass weights on fixed samples. Agreement between TNG runs does not establish numerical convergence.

Most spectroscopically selected dwarf groups in \pasacitet{Micic2026} favour binding in SHMR-based NFW potentials. Our extended, often weak tidal links represent a different selection, precluding a direct comparison of binding fractions.

\subsection{Implications for dynamical mass estimates}

DDO~47 illustrates the difficulty of interpreting large dynamical mass-to-light ratios \pasacitep{Tully2006,MakarovUklein2012}. For KK~65 and UGC~4115 at projected separations of 39.0 and 608.6 kpc, we obtain $M_p=5.6\times10^9$ and $3.84\times10^{12}\,M_\odot$, respectively (Table~\ref{tab:main}). Even the projected minimum mass for UGC~4115 is 3.86 times the combined M13 masses (Table~\ref{tab:binding}).

In TNG50-1 the large separations of cross-FoF companions explain much of the rise in $M_p$. Their motions need not trace the primary halo. The median paired change in the absolute error $|M_p/M_{200\mathrm{c}}-1|$ is positive with the Hubble term and consistent with zero without it. The absolute logarithmic error decreases in both cases because the inner estimates are typically low. This selected sample yields no general mass correction \pasacitep{VanKempen2026Halo}. Two satellites of the same halo may trace its potential (Section~\ref{sec:projected_results}).

Binding UGC~6451/6456 requires a substantial mass even at the projected separation, and more at a larger true separation. A more massive halo or motion in a larger potential may explain the velocities. Stellar features around UGC~6456 \pasacitep{Sacchi2024} do not establish an interaction with UGC~6451.

Precise relative distances can distinguish compact from extended systems, but dynamical interpretation also requires transverse motions and the mass distribution.
\section{Conclusions}

Our compilation comprises 23 candidate dwarf associations (56 galaxies), including 16 pairs, and seven additional subsystems in larger groups. For the principal links the median projected separation and absolute velocity difference are 64 kpc and $31\,\mathrm{km\,s^{-1}}$. Eleven links extend beyond two inferred halo radii in both SHMRs. Within the ELVES-Dwarf coverage, close satellites are confirmed and two distant neighbours are independent hosts.

Bound subhalo masses recover the centrals of inner satellites more often than luminosities. In the three full TNG volumes, 87--90\% of the added links cross FoF boundaries, mostly between centrals with weak tidal contributions. In the reference LV mocks the pooled fractions are 60--63\%. The SHMR-based excess of LV links depends on massive disturbers and extrapolated weights. None of the 76 common additions with velocities meets the 80\% retention criterion under both SHMRs and distance prescriptions.

The median $M_p$ is $4.50\times10^{10}\,M_\odot$, with a median $M_p/L_{K,\mathrm{primary}}$ of $123\,M_\odot/L_\odot$. For the selected TNG50-1 centrals, distant companions more often give estimates above the catalogue mass, even with peculiar velocities alone. The effect on accuracy depends on the initial underestimate and error metric. UGC~6451/6456 merits particular attention, as does the contrast in stellar and atomic gas masses of UGC~2716/2684.

Sensitive H\,I surveys (WALLABY, \citealt{Murugeshan2024}, and FASHI, \citealt{ZhangFASHI2026}) can extend the census, while MHONGOOSE \pasacitep{deBlok2024} reveals gas structure. Faint or optically undetected H\,I sources may be candidate galaxies or tidal debris \pasacitep{OBeirne2025}. Spectroscopy of gas-poor dwarfs can revise host assignments \pasacitep{Southon2025}. Precise TRGB distances to both members of HIPASS1558--10/Dw1552--1027 and NGC~4688/KK~164 (Section~\ref{sec:spatial_structure}) and independent masses would clarify their dynamical nature.

\section*{Acknowledgements}
We used the \href{https://www.sao.ru/lv/lvgdb/}{Local Volume Galaxy Database} (LVGDB), maintained at the Special Astrophysical Observatory, the NASA/IPAC Extragalactic Database (NED), operated by the California Institute of Technology under contract with NASA, and the Extragalactic Distance Database (EDD).

We thank the IllustrisTNG team for making the simulation catalogues publicly available and L.~Makarova and her collaborators for providing the new TRGB distances to UGC~6451 and UGC~6456.

ChatGPT (OpenAI, GPT-6.2; \url{https://chatgpt.com/}) was used between 22 November and 7 December 2026 to assist with manuscript preparation, bibliographic verification and the development of computational analysis scripts. The authors take full responsibility for the scientific content and conclusions of this work.

\section*{Author contributions}
K.A.K. and I.D.K.: conceptualisation, methodology, investigation, data curation and writing (original draft, review and editing). K.A.K.: formal analysis, software, validation and visualisation. I.D.K.: supervision.

\section*{Conflicts of Interest}
None.

\section*{Data availability}
Measurements are from LVGDB (June 2026), the revised EDD optical TRGB table (1 December 2026) and the sources cited in the tables. The recent TRGB distances to UGC~6451 and UGC~6456 are unpublished. The observational data tables, reduced IllustrisTNG simulation catalogues, intermediate numerical results, and Python scripts required to reproduce the principal results and figures of this study are publicly available on Zenodo \citep{KozyrevKarachentsev2026data}. Simulation catalogues are available from IllustrisTNG \pasacitep{TNGDataRelease2019}.
\begin{figure*}[!t]
\centering
\includegraphics[width=0.98\textwidth]{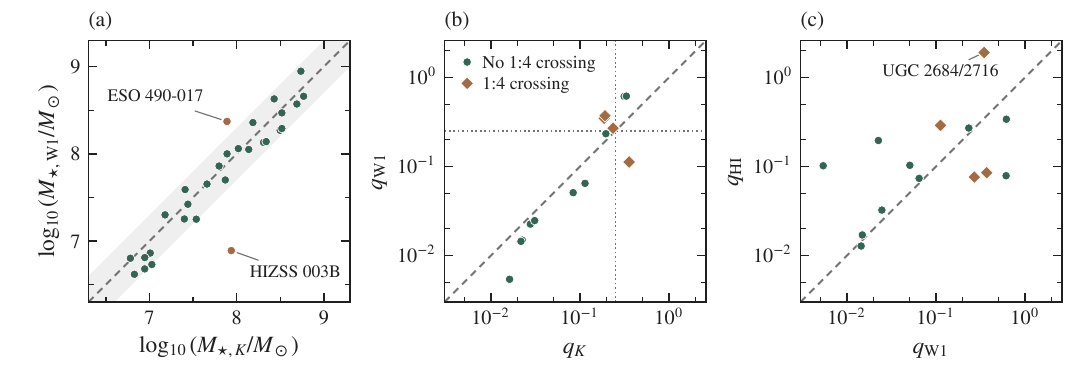}
\caption{Stellar and atomic-gas masses. (a) Stellar masses from WISE $W1$ compared with $M_{\star,K}=0.6L_K$ for the 29 principal galaxies with $Q_{\rm w}\geq2$. The grey band spans $\pm0.3$ dex around equality. Ochre points indicate ESO~490--017 and HIZSS~003B. Photometric uncertainties are not given in the EDD table. (b) $W1$ stellar-mass ratios ($q_{\mathrm{W1}}$) and $K$-band luminosity ratios ($q_K$) for the 14 links with measurements of both components. The dotted lines mark 0.25. (c) H\,I mass ratios ($q_{\mathrm{HI}}$) and $W1$ stellar-mass ratios for the same links. In (b) and (c), ochre diamonds mark the four links for which $q_K$ and $q_{\mathrm{W1}}$ lie on opposite sides of 0.25. Pine-green circles mark the remaining ten links. H\,I masses are scaled to the adopted distances. All ratios in (b) and (c) are companion-to-primary.}
\label{fig:wise-mass}
\end{figure*}
\appendix
\section{Sample selection and distance uncertainties}\label{app:sample_distance}
\renewcommand{\thetable}{\Alph{section}\arabic{table}}
\renewcommand{\thefigure}{\Alph{section}\arabic{figure}}

\subsection{The observed sample and the revised distance scale}

Within the nominal limits, LVGDB lists 83 distinct dwarf links, 38 with both velocities. Table~\ref{tab:main} includes 31 of these, the dw0741+4005 link (velocity measured subsequently) and the NGC~5023 system. A new HST distance to GALFA Dw4 of $3.10^{+0.16}_{-0.17}$ Mpc \pasacitep{Bennet2022} in place of 7.22 Mpc excludes GALFA Dw4--Orion. Three of the six other omitted links have large radial velocity differences: LV~J1052+3628--UGC~5983 (289\,km\,s$^{-1}$), LV~J1052+3639--UGC~5983 (254\,km\,s$^{-1}$) and NGC~4700--PGC~974136 (417\,km\,s$^{-1}$). Orion--UGC~3303 has a projected separation of about 610\,kpc and a velocity difference of 151\,km\,s$^{-1}$. VV747 (HS1053+3624--VV747) has a group membership distance. KK~197--KKs~55 remains a possible satellite pair of Cen~A \pasacitep{Muller2019CenA}.

LVGDB lists 17 reciprocal and 16 one-way principal links. The revised EDD scale and luminosities (Section~\ref{sec:lv_galaxies}) recover 31 (45 directed assignments). We retain NGC~4455--KKH 80 and NGC~5023--dw1313+46 from the earlier compilation, though luminosity weighting no longer recovers them. This sample differs from the recalculated catalogue-wide hierarchy.

\subsection{Comparison with ELVES-Dwarf}

We match ELVES-Dwarf counterparts within 30 arcsec (60 arcsec for ESO~154--023), with the second-nearest candidate more than twice as far away in angle. We use archived in-footprint classifications for confirmed and rejected candidates and available coverage flags (including unknowns) for the 18-link comparison. The discrimination statistic is the difference in mean host-assignment fractions for confirmed and rejected candidates (Section~\ref{sec:elves_results}).

\subsection{Distance errors and sensitivity to the adopted measurements}

We adopt the larger of the reported modulus error and the reference or broad floor (Table~\ref{tab:distance-error-models}), or the floor alone when no error is given. TRGB distances and dw0741+4005 share a zero-point term per realisation. Membership distances for LV~J0616--5745, HIZSS~003B, KK~78 and PGC~623912 follow the draws for ESO~121--020, HIZSS~003, DDO~64 and ESO~383--091, respectively, with additional Gaussian linear-distance scatter. Other membership distances are perturbed independently in linear distance (unknown covariances). Non-positive distance draws are resampled.

\begin{table}[tbp]
\centering
\caption{Distance-error prescriptions for the Monte Carlo experiments. Values are $1\sigma$ dispersions in distance modulus, except for the additional linear scatter in membership distances. TRGB distances and dw0741+4005 share the zero-point term in each realisation.}
\label{tab:distance-error-models}
{\footnotesize\setlength{\tabcolsep}{5pt}\renewcommand{\arraystretch}{1.07}
\begin{tabular}{@{}lcc@{}}
\toprule
Error term & Reference & Broad \\
\midrule
TRGB [mag] & 0.10 & 0.20 \\
SBF [mag] & 0.20 & 0.35 \\
Tully--Fisher [mag] & 0.40 & 0.65 \\
Numerical action [mag] & 0.50 & 0.75 \\
Brightest stars [mag] & 0.70 & 0.95 \\
Shared zero point [mag] & 0.04 & 0.08 \\
Group member [Mpc] & 0.15 & 0.40 \\
\bottomrule
\end{tabular}}

\end{table}

For dw0741+4005 we interpolate the ELVES modulus quantiles with linear tail extrapolation \pasacitep{Li2026a,Li2026b} and add the shared zero point. Errors of 0.34 and 0.15 mag for UGC~7950 and PGC~886203 are subject to SBF floors. We apply TF floors to baryonic TF, TRGB floors to other resolved-star and geometric indicators and NAM floors to redshift distances. The 0.064 mag error of DDO~68-C \pasacitep{Correnti2025} is subject to the TRGB floor. For UGC~6451/6456 we assume independent TRGB dispersions of 0.10 and 0.20 mag (reference and broad). Published errors may include calibration terms of unknown covariance.

We recalculate the LV hierarchy over 2048 realisations per prescription, scaling luminosities by $(D/D_{\rm nominal})^2$. Both experiments include the Milky Way at the origin with $M_K=-24.2$ \pasacitep{Just2015}. The precision forecast (Section~\ref{sec:spatial_structure}, 8192 realisations) retains nominal distances, shared TRGB error and membership dependence unless measured independently.

In each of 80,000 joint realisations per distance prescription we draw one velocity per galaxy with Gaussian errors. The central 68\% intervals of the sample-median $M_p$ are (4.27--5.83) and (4.20--5.93) in $10^{10}\,M_\odot$. These are conditional sensitivities, distinct from bootstrap intervals and true-mass estimates. Using positive reported TRGB errors without floors has little effect (calibration covariance remains uncertain). Alternative $K_s$ photometry for DDO~46 and DDO~47 \pasacitep{src2010ApJ716792F,src2005AJ1301593V} gives 94, 246 and 268 nominal links (luminosity, M13 and RP17, without the Milky Way). Pending resolution of the differences we retain the catalogue photometry.

\subsection{Selection of simulated galaxies and synthetic LV catalogues}

For TNG targets and disturbers we require SubhaloFlag = 1, positive stellar mass, $-60<M_K<20$ and $N_4\geq100$ ($M_{K,\odot}=3.27$ mag). The dwarf counts are 16,954, 4,273, 236 and 21,852 in TNG50-1, TNG50-2, TNG50-3 and TNG100-1. Common cuts for targets and disturbers in the three higher-resolution runs additionally require $M_\star\geq10^8\,M_\odot$ and $\log_{10}(L_K/L_\odot)\geq8$. We use $h=0.6774$ and periodic minimum-image separations. Inner satellites require valid catalogue halo masses and radii.

Observers are centrals with halo masses $(0.7\text{--}2)\times10^{12}\,M_\odot$ and serve only as disturbers. We pair objects randomly without replacement in bins with edges $\log_{10}(L_K/L_\odot)=-20,6,7,8,9,10,11,11.5,20$ and distances 0, 2, 5, 8 and 13 Mpc. Medians are taken over realisations and then observers. Updating LV donor distances and luminosities at fixed membership, matches and error multipliers changes reference M13 and RP17 count ratios from 2.98 and 3.49 to 2.95 and 3.46 (TNG50-1 LV counterparts), and from 2.62 and 3.41 to 2.79 and 3.45 (TNG100-1). Median matched dwarf distances are 10.23 and 9.26 Mpc in TNG50-1 and its LV counterpart. Within 1 Mpc of matched sources the median log luminosity density is 0.66 dex higher in TNG100-1 than in its LV counterpart.
\section{WISE stellar masses and atomic gas}\label{app:wise}

Of the 71 galaxies in Tables~\ref{tab:main} and \ref{tab:subgroups}, 49 have positional matches in the 605-entry EDD WISE table \pasacitep{Tully2026}, 43 with usable $W1$ masses. Of the principal galaxies, 29 (including both members of 14 links) have $Q_{\rm w}\geq2$. We use $M_\star/L_{W1}=0.5\,M_\odot/L_\odot$ and scale EDD masses by $(D_{\rm paper}/D_{\rm EDD})^2$.

Figure~\ref{fig:wise-mass}a compares these masses with $M_{\star,K}=0.6L_K$. The median $\log_{10}(M_{\star,W1}/M_{\star,K})$ is $-0.108$ dex and its median absolute value 0.169 dex. Excluding ESO~490--017 (foreground-star contamination) and HIZSS~003B (crowding) reduces the rms difference from 0.269 to 0.168 dex. EDD quality flags are not individual mass uncertainties.

Of 14 principal links with both $W1$ masses, five have $q_{\mathrm{W1}}\geq0.25$ and three $q_K\geq0.25$ (Figure~\ref{fig:wise-mass}b). UGC~2716--UGC~2684, ESO~490--017--ESO~489--056, DDO~47--KK~65 and DDO~161--UGCA 319 cross this illustrative 1:4 boundary, even at a common distance per pair. For $Q_{\rm w}\geq3$ and $Q_{\rm w}\geq4$, three of 12 and two of seven links cross it. Using $W1$ masses in M13 leaves the halo-radius and minimum-mass classifications unchanged for all 14 links: seven beyond one model radius, six beyond two, and two with $\mathcal R>1$.

All 29 galaxies in this photometric subsample have H\,I masses, scaled as $D^2$ to the adopted distances, with upper limits and missing values kept separate. The median atomic-gas fraction (including helium), $1.33M_{\mathrm{H\,I}}/(M_\star+1.33M_{\mathrm{H\,I}})$, is 0.71. The companion-to-primary ratio of $M_{\mathrm{H\,I}}/M_\star$ ranges from 0.13 to 19 (median 1.15).

UGC~2684 contains 1.91 times the H\,I mass of UGC~2716 but only 0.35 times its $W1$ stellar mass (Figure~\ref{fig:wise-mass}c). The subsample favours detectable, relatively luminous, gas-rich dwarfs. The H\,I data have varying angular resolution and possible flux confusion for close galaxies.
\FloatBarrier
\bibliographystyle{mnras}
\bibliography{references}
\end{document}